\documentclass[twocolumn]{aastex631}
\usepackage{amsmath}
\usepackage{comment}

\usepackage{booktabs}

\newcommand{\pfrac}[2]{\left( \frac{#1}{#2} \right)}

\newcommand{\rp}{r_{\rm p}}

\newcommand{\rtidal}{r_{\rm t}}

\newcommand{\Rg}{R_{\rm g}}

\newcommand{\MBH}{M_{\bullet}}
\newcommand{\MdotEdd}{\dot{M}_{\rm Edd}}
\newcommand{\rhod}{\rho_{\rm d}}
\newcommand{\Sigmad}{\Sigma_{\rm d}}

\usepackage[T1]{fontenc}

\submitjournal{ApJL}

\begin{document}

\title{Disk Instability Models of Quasi-Periodic Eruptions and Other Recurring Nuclear Transients}

\correspondingauthor{Itai Linial}
\email{il2688@nyu.edu}

\author[0000-0002-8304-1988]{Itai Linial}\thanks{NHFP Einstein Fellow}
\affiliation{Center for Cosmology and Particle Physics, Physics Department, New York University, New York, NY 10003, USA}

\author[0000-0001-9185-5044]{Eliot Quataert}
\affiliation{Department of Astrophysical Sciences, Princeton University, Peyton Hall, Princeton, NJ 08540, USA}

\begin{abstract}

We describe phenomenological models in which quasi-periodic eruptions (QPEs) and other recurring nuclear transients (RNTs) are powered by unstable accretion disks, either warped disks that  episodically tear or radiation pressure unstable disks. These models predict a strong positive correlation between flare energy and recurrence time, consistent with observations. The X-ray binary GRS 1915 and the optically selected RNT ASASSN-14ko lie on the same correlation. By contrast, we show that star-disk collision models struggle to explain the energetics of the longest recurrence time QPEs, including AT 2019qiz, AT 2022upj, and {\it Ansky}.  In unstable disk models, QPE recurrence times require the unstable region to lie surprisingly close to the last stable circular orbit.   
Unstable disk models naturally explain the irregular timing of many QPEs and predict that the recurrence time evolves secularly in response to changes in the disk structure. This can explain the rapid recurrence time increase in {\it Ansky} and decrease in ASASSN-14ko. Tearing disk models predict that QPEs following TDEs should likely increase in recurrence time, while radiation pressure unstable disk models predict the recurrence time decreases as the disk spreads, and cease when the accretion rate falls below $\sim0.04 \, \dot M_{\rm Edd}$.  Unstable disk models struggle to explain the stable recurrence times and low flare to quiescence luminosity ratios in GSN 069 and eRO-QPE2. This suggests that either new theoretical models are needed or there may be two sources of QPEs: star-disk collisions at shorter recurrence times and disk instability at longer recurrence times.
\end{abstract}


\section{Introduction} \label{sec:intro}

Observations over the last decade have revealed a new class of extragalactic transients: repeating nuclear transients (RNTs) in galactic nuclei.  These include quasi-periodic eruptions (QPEs) primarily detected as soft X-ray flares with recurrence times of a few hours to a week \citep{Miniutti_2019,Giustini_2020,Arcodia_2021}, and recurring optical and X-ray flares with longer recurrence times of months to years \citep{Payne_2021,Liu_obs_24, Somalwar2025,Makrygianni2025,Hinkle2026}.

The origin of QPEs in particular and of RNTs in general remains uncertain. Several of the proposed models invoke an orbiter interacting with the SMBH or its surrounding gaseous environment, and ascribe the flares' recurrence time to the orbiter's orbital period. In one flavor of QPE models, the flares are powered by repeated, partial tidal stripping of mass from the outer layers of an orbiting white-dwarf or He-star \citep{King_2020,Zhao_2021}, or a low-mass main-sequence star \citep{Metzger_2022,Krolik_Linial_2022,Linial_Sari_2023,Lu_Quataert_23}. Because of the short observed recurrence times of QPEs, models invoking main sequence orbiters require relatively low eccentricity. The same stars on much more eccentric orbits could produce partial TDEs observable as optically selected RNTs \citep{Liu_23,Liu_25,Bandopadhyay2025}.
In another class of QPE models, flares are powered by a compact object or low-mass star colliding with an accretion disk around the SMBH.  Repeated flares are powered by the disk material shocked by the orbiter \citep{Linial_Metzger_23,Franchini_23,Tagawa_23,Vurm_25,Huang_25}, or by stripped stellar material shocked as it collides with the disk \citep{Yao2025,Yao2026_streams,Linial2025}.

A very different model for RNTs invokes accretion disk dynamics to explain the observed repeating flares.  These include models of thermal and viscous instabilities in radiation pressure supported disks \citep{Pan_22,Sniegowska_23,Kaur2023} and models of `disk tearing' in strongly warped disks \citep{Raj2021}.  The rich and varied time variability of luminous Galactic X-ray binaries such as GRS 1915+105 \citep{Belloni2000,Neilsen2011}, although far from being theoretically understood, is an observational case that the unstable disk hypothesis should be seriously considered.   

There has been significantly more theoretical work on orbiter models of RNTs than on disk instability models. This is in part because the physical processes in orbiter models are better understood than the comparatively poorly understood physics of non-linear warps and radiation pressure-driven accretion disk instabilities.  However, some recent observations are challenging to understand within the framework of orbiter models. First, some QPEs and RNTs show substantial changes in their recurrence times, that are not easy to reconcile with the stable clock expected in orbiter models, even accounting for post-Newtonian precession, period changes due to disk drag, etc. \citep{Linial_Quataert_24a}.  This includes sources for which the recurrence time varies erratically by of order the recurrence time itself (e.g., the QPE sources eRO-QPE1, \citealt{Arcodia_22}, AT 2022upj \citealt{Chakraborty_25}, and the RNT J045650, \citealt{Liu_obs_2023}).  The most extreme example of the surprising timing in the context of the orbiter model is the QPE source \textit{Ansky}, whose recurrence time increased from $5 \, \rm d$ in 2025 to $12 \, \rm d$ in 2026 \citep{Chakraborty_26}; the optically selected RNT ASASSN-14ko has a recurrence time that is decreasing at a rate $\dot P \simeq -0.0026$ \citep{Payne2023} that is also difficult to understand theoretically \citep{Linial_Quataert_24a}.   A second challenge to the orbiter models is that the energetics of the observed flares in QPEs at the longest recurrence times $\gtrsim$ days are challenging to understand, as we will show in this Letter.   This includes AT2019qiz, the paradigmatic example of the QPE-TDE connection \citep{Nicholl2024}.

Motivated by these possible tensions, in this Letter we explore predictions of unstable disk models for RNTs.   We specifically consider the predictions of phenomenological models for disk tearing and radiation pressure unstable disks (we consider the two pieces of physics separately even though real disks could potentially be both radiation pressure unstable and warped!).  Although the physics in both cases is uncertain, several broad features of  unstable disk predictions are generic and can be fruitfully compared against observational constraints and against the predictions of the stellar orbiter model.   The disk tearing model and its predictions are described in \S \ref{sec:tearing} while our phenomenological radiation pressure unstable disk model and its predictions are in \S \ref{sec:rad}. We describe general predictions for the recurrence time evolution in \S \ref{sec:trecevol}, and consider the evolution of an unstable disk formed following a tidal disruption event in \S \ref{sec:accum}. The theoretical model is compared to observations in \S \ref{sec:obs}, followed by a summary and discussion in \S \ref{sec:disc}.

\section{Recurring Flares from Unstable Accretion Disks}

Disk instabilities produce recurrent flares through a limit-cycle behavior, which can be summarized as follows. A disk is fed at a rate $\dot{M}$, whether by viscous inflow from larger radii in the same disk, or by some external source. Interior to a radius $R_{\rm inst}$, there is no stable disk configuration that can sustain this accretion rate. As a result, only a fraction $f_{\rm Q} < 1$ of the supplied mass accretes onto the central object at a rate $\dot{M}_{\rm Q} = f_{\rm Q}\dot{M}$. Neglecting outflows, the remaining mass accumulates locally near $R_{\rm inst}$ at a rate $\dot{M}_{\rm accum} = (1 - f_{\rm Q})\dot{M}$. This accumulation phase lasts for a recurrence time $t_{\rm rec}$, after which the stored disk mass, $M_{\rm accum} \approx \dot{M}_{\rm accum} t_{\rm rec}$, is rapidly accreted over a timescale $t_{\rm fl} \ll t_{\rm rec}$. This produces an accretion powered flare with $\dot{M}_{\rm fl} \approx (t_{\rm rec}/t_{\rm fl})\,\dot{M}_{\rm accum}$, such that the time-averaged accretion rate equals $\dot{M}$.

During the accumulation phase, the system radiates through two channels: accretion onto the central object with radiative efficiency $\eta_{\rm Q}$, and the release of gravitational energy by material settling at $R_{\rm inst}$. The total quiescent luminosity is therefore\footnote{The two contributions to the quiescent emission differ in typical blackbody temperatures, as $T(R_{\rm inst})/T(R_{\rm d,in}) \approx ((1-f_{\rm Q})/f_{\rm Q})^{1/4} (R_{\rm inst}/R_{\rm d,in})^{-3/4}$, where $R_{\rm d,in}$ is the disk's inner radius. We focus here on bolometric luminosities, and assume a relatively mild temperature contrast between the two components.}
\begin{equation}
  L_{\rm Q} \approx \left[ \eta_{\rm Q} f_{\rm Q} c^2
    + \,(1 - f_{\rm Q}) \frac{G \MBH}{2R_{\rm inst}} \right] \dot{M}
  \equiv \eta_{\rm Q,eff}\,\dot{M} c^2 ,
\end{equation}
where
\begin{equation}
  \eta_{\rm Q,eff} = \eta_{\rm Q} f_{\rm Q} + (1 - f_{\rm Q}) \frac{R_{\rm g}}{2R_{\rm inst}}
\end{equation}
and $R_{\rm g} \equiv G\MBH/c^2$ is the gravitational radius.

The total flare energy, $E_{\rm fl} = \eta_{\rm fl} M_{\rm accum} c^2$ is thus related to the total energy radiated during quiescence, as
\begin{equation} \label{eq:E_fl_LQ_t_rec_gen_1}
    \frac{E_{\rm fl}}{L_{\rm Q} t_{\rm rec}} = \frac{\eta_{\rm fl}(1-f_{\rm Q})}{\eta_{\rm Q,eff}} \,,
\end{equation}
where $\eta_{\rm fl}$ is the radiative efficiency during phase of enhanced accretion.

As we later show, for the sources we consider here, typically $R_{\rm inst}/\Rg \simeq 10-10^2$. Taking $0.1<f_{\rm Q} <0.9$ and setting $\eta_{\rm fl} = \eta_{\rm Q}=0.1$, the dimensionless coefficient in Eq.~\eqref{eq:E_fl_LQ_t_rec_gen_1} spans the range $\sim(0.1-6)$.  We expect that on average, systems with  larger $R_{\rm inst}/\Rg$ will have longer recurrence times and larger values of $E_{\rm fl}/(L_{\rm Q} t_{\rm rec})$ because of lower $\eta_{\rm Q, eff}$.

The best studied black hole sources with limit cycle behavior produced by disk instability are soft X-ray transients, in which the instability is due to hydrogen ionization \citep{Hameury2020}.  In soft X-ray transients, the ratio $E_{\rm fl}/(L_{\rm Q} t_{\rm rec})$ is observed to be $\sim 10^{2-3}$, larger than we have just motivated for RNTs (see, e.g., \citealt{McClintock2003} for XTE J1118+480 in quiescence, \citealt{Froning2011} for A0620-00 in quiescence and \citealt{Chen1997} and \citealt{McClintock2004} for outburst energies).   This is because the hydrogen ionization instability occurs in the outer disk, increasing $R_{\rm inst}$, and the quiescent accretion is radiatively inefficient, decreasing $\eta_{\rm Q}$; both effects decrease $\eta_{\rm Q, eff}$ in Eq.~\eqref{eq:E_fl_LQ_t_rec_gen_1} and increase $E_{\rm fl}/(L_{\rm Q} t_{\rm rec})$ relative to the fiducial values considered here for RNTs.  

\begin{figure}
    \centering
    \includegraphics[width=\linewidth]{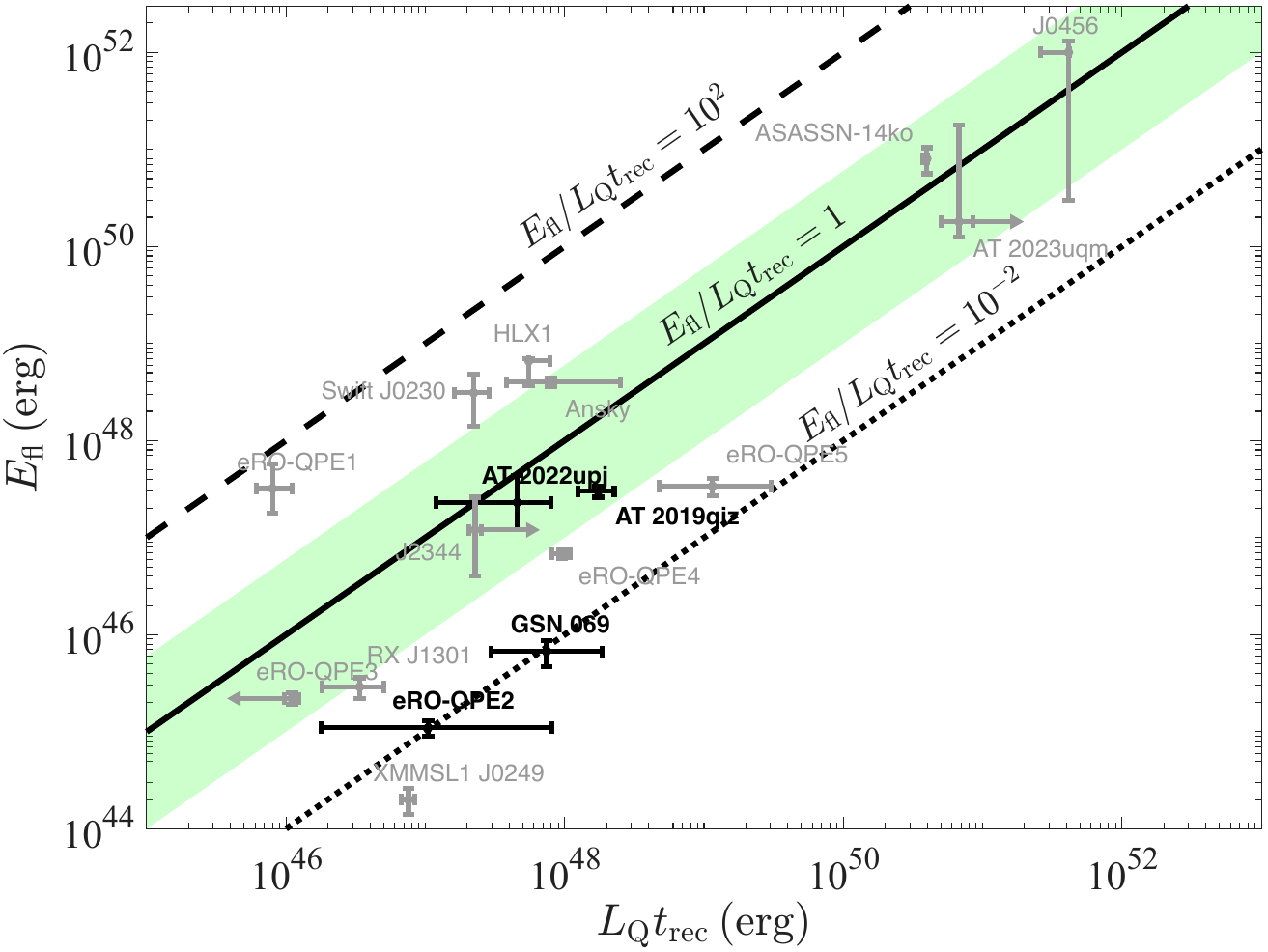}
    \includegraphics[width=\linewidth]{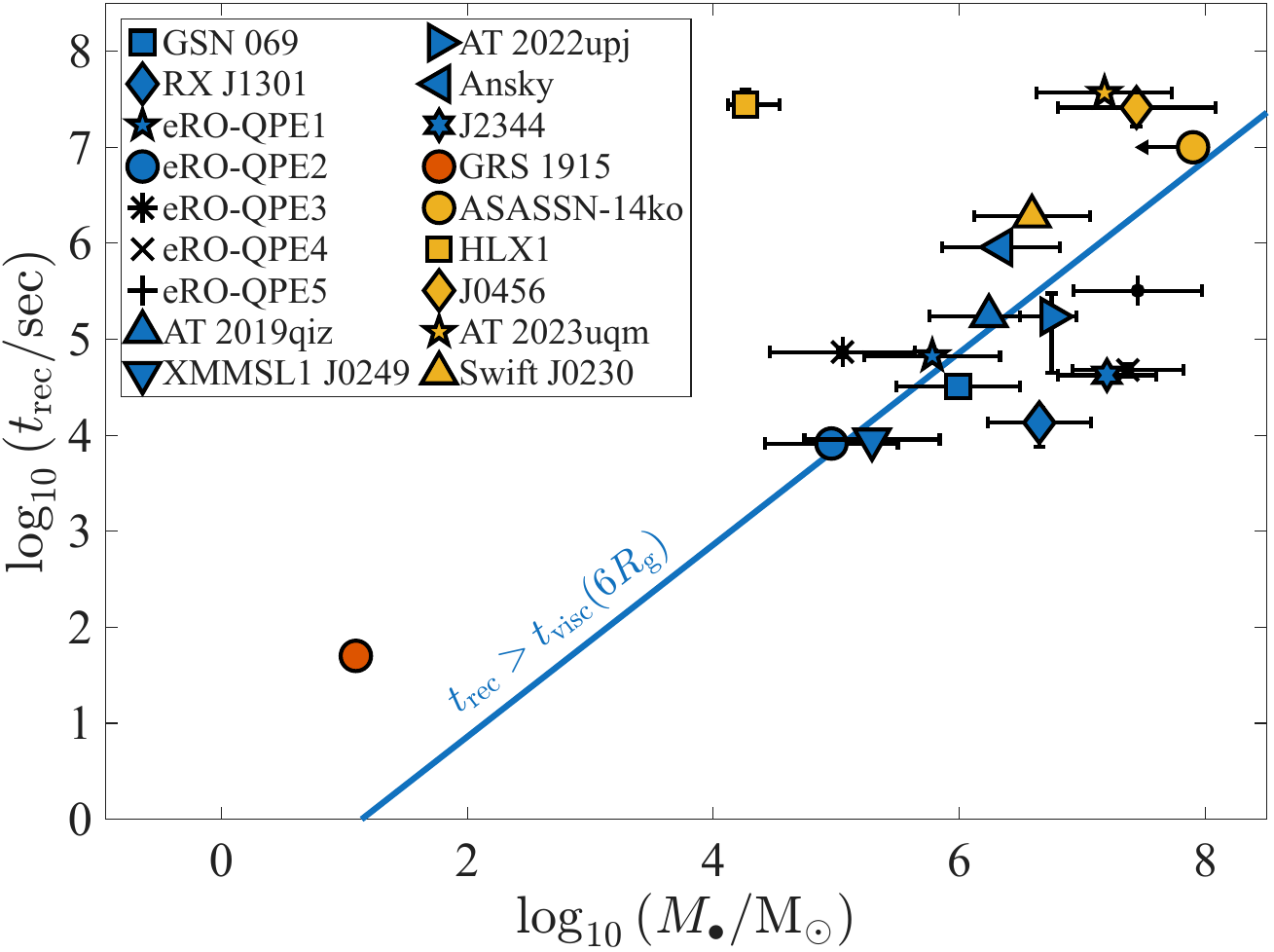}
    \caption{\textbf{Top panel}: Flare energy versus energy radiated during quiescence. The shaded region corresponds to the most plausible disk-instability scenario, as captured in Eq.~\ref{eq:E_fl_LQ_t_rec_gen_1} for a range of assumed parameters ($\eta_{\rm Q}=\eta_{\rm fl}=0.1$, $10<R_{\rm inst}/\Rg < 10^2$ and $0.1<f_{\rm Q}<0.9$). Sources with robust estimates of the bolometric quiescent luminosity are boldfaced.
    \textit{Bottom panel}: Flare recurrence time in various repeating sources versus black hole mass: QPEs in blue, the galactic X-ray binary GRS 1915 in red and the optical/X-ray long-period RNTs in yellow. The blue line corresponds to the viscous time at the ISCO of a non-spinning BH assuming $\alpha h^2 = 10^{-3}$ (Eq.~\ref{eq:trec}).  Given their recurrence times and BH mass estimates, disk instability models of QPEs require the unstable region of the disk to lie close to the ISCO.}
    \label{fig:trec}
    \label{fig:E_fl_vs_E_Q}
\end{figure}

We plot the bolometric flare energy versus energy radiated in quiescence for several recurring nuclear transients in the top panel of Fig.~\ref{fig:E_fl_vs_E_Q}. Robust estimates of the bolometric quiescent luminosity in QPEs are made possible when multiwavelength data is available (i.e., UV/optical and X-rays). Such analyses were performed in a handful of sources indicated by a boldfaced label in Fig.~\ref{fig:E_fl_vs_E_Q} (AT 2019qiz, eRO-QPE2, GSN 069, AT 2022upj, \citealt{Nicholl2024,Wevers_2025,Guolo_25,Chakraborty_25}). In other sources, bolometric corrections are applied to obtain $L_{\rm Q}$ from the quiescent X-ray emission and are more uncertain. The shaded region in Fig.~\ref{fig:E_fl_vs_E_Q} corresponds to $0.1 < E_{\rm fl}/L_{\rm Q}t_{\rm rec} < 6$, as in Eq.~\eqref{eq:E_fl_LQ_t_rec_gen_1}.

The QPE sources AT 2019qiz, AT 2022upj radiate comparable energy during the flare and quiescent phases ($E_{\rm fl}/L_{\rm Q}t_{\rm rec} \approx 0.2-1.5$), as expected in a disk instability scenario.\footnote{We note that the quiescent luminosity in AT 2022upj corresponds to \textit{Swift} observations that predate the detection of QPEs with \textit{NICER}, where the quiescent level was not detected \citep{Chakraborty_25}.} We show in Appendix \ref{sec:EMRIapp} and Fig.~\ref{fig:Eflare} below that the flare energetics for these systems are also difficult to explain in EMRI-disk collision models.   In contrast, the flares of eRO-QPE2 and GSN 069 carry far less energy compared to that radiated in quiescence ($E_{\rm fl}/L_{\rm Q}t_{\rm rec} \lesssim 10^{-2}$). This discrepancy is challenging to reconcile in a disk instability scenario, as it either requires fine tuning of $f_{\rm Q} \gtrsim 0.99$ (i.e., less than 1\% of the supplied mass is accumulated in the disk during quiescence), or that $\eta_{\rm fl} \lesssim 10^{-2} \eta_{\rm Q}$. While the radiative efficiency may decrease as $\dot{M}$ exceeds the Eddington rate, the observed flare luminosities in these sources are likely sub-Eddington, and we therefore disfavor this possibility. In light of the above flare/quiescent energetics arguments, we deem the disk-instability scenario less plausible for eRO-QPE2 and GSN 069.   We  show in Fig.~\ref{fig:Eflare} below that the flare energetics for these systems are consistent with EMRI models and discuss other considerations in \S \ref{sec:disc}.

\textit{Ansky} and {eRO-QPE1} both lie above the region in Fig.~\ref{fig:E_fl_vs_E_Q} that is compatible with a disk instability picture given their recurrence times and plausible instability radii.   However, the bolometric correction to the observed quiescent emission is quite uncertain. These sources are thus plausibly compatible with disk instabilities if $L_{\rm Q} t_{\rm rec}$ is underestimated by a factor of a few.    

Partial tidal disruptions of stars on short period orbits could occupy the parameter space with $E_{\rm fl}/(L_{\rm Q} t_{\rm rec}) \gtrsim 1$ or $E_{\rm fl}/(L_{\rm Q} t_{\rm rec}) \gg 1$  in Fig.~\ref{fig:E_fl_vs_E_Q} if the bulk of the disk mass accretes between partial disruptions.   We do not think this is a viable explanation for systems with recurrence times $t_{\rm rec} \sim$ days-weeks because of the long fallback timescales in TDEs and long disk viscous times (and, indeed, TDEs have flare durations of months; e.g., \citealt{Yao2023}).   However, for systems with longer recurrence times approaching years, partial TDE models are attractive, and have been proposed for, e.g., ASASSN-14ko \citep{Payne_2021}, HLX-1 \citep{Yu2026} and eRASSt J045650.3‒203750 \citep{Liu2024}.   We return to the question of whether these might instead be produced by disk instabilities in \S \ref{sec:obs} and \S \ref{sec:disc}.

\subsection{Recurrence time}

The bottom panel of Fig.~\ref{fig:trec} shows the recurrence time of various sources, including QPEs, the galactic X-ray source GRS 1915, and a few sources repeating on months-years timescale, as a function of their estimated BH mass. Within disk instability models, the recurrence time is typically set by the disk's viscous time at the instability radius, during its quiescent phase
\begin{equation}
    t_{\rm rec} \approx t_{\rm v} = \Omega_{\rm k}^{-1} (\alpha h^2)^{-1} \,,
\end{equation}
where $\Omega_{\rm k} = \sqrt{G\MBH / R_{\rm inst}^3}$ is the Keplerian frequency, $\alpha$ is the dimensionless viscosity parameter and $h \equiv H/R$ is the disk's aspect ratio, evaluated at $R_{\rm inst}$. For a given $\MBH$, there is thus a lower limit on the allowed range of $t_{\rm rec}$, set by the viscous time at the innermost stable circular orbit (ISCO), namely
\begin{multline}
    t_{\rm rec} > t_{\rm v}(R_{\rm isco}) =  20 \, {\rm hr} \, \pfrac{R_{\rm isco}}{6\Rg}^{3/2} \pfrac{10^{-3}}{\alpha h^2} M_{\bullet,6} \,,
    \label{eq:trec}
\end{multline}
where the ISCO radius was normalized to that of non-spinning SMBH. This lower limit is shown in the bottom panel of Fig.~\ref{fig:trec} for a fiducial $\alpha h^2 = 10^{-3}$. We note that the unstable disk interpretation requires the unstable region of the disk to be quite close to the ISCO; in a few sources (RXJ J1303 and J2344) the recurrence times appear too short to be consistent with unstable disks unless $\alpha h^2 \gtrsim 10^{-2}$ and/or the black hole masses are overestimated. {The dimensionless stress $\alpha$ tends to increase close to the ISCO in GRMHD models of black hole accretion, which may somewhat alleviate this tension (e.g., Fig. 5 of \citealt{Zhang2026}).}

Thus far, we considered a generic picture for a disk instability origin of recurring flares, without specifying the underlying physical mechanism driving the instability. In the following sections, we discuss two potential instabilities -- tearing of warped disks (\S \ref{sec:tearing}) and radiation-pressure unstable disks (\S \ref{sec:rad}).

\section{Instability due to Disk Tearing}
\label{sec:tearing}
The observational association of QPEs with tidal disruption events (TDEs) \citep{Miniutti_2019,Nicholl2024,Bykov_25,Baldini_26} or other `disk formation' events \citep{Hernandez-Garcia_25} motivates considering the impact of misalignment between the disk's angular momentum and that of the black hole. The reason is that the angular momentum of the incoming star in a TDE is generally uncorrelated with the spin of the black hole\footnote{Correlation between the angular momentum of the disrupted star and the black hole spin may be present if, e.g., TDEs are produced from stars embedded in an AGN disk \citep{Ryu_24}.} (this is plausible, but less certain, for an incoming gas cloud on a high eccentricity orbit).  Order unity tilt should thus be generic \citep{Stone2012,Winter-Granic_26,Mummery2026_lt}.   One prediction of strongly tilted disk models is that the disk can `tear', i.e., an inner part of the disk can dynamically decouple from the outer disk with each region  precessing independently.  Such tearing has primarily been studied in SPH simulations \citep{Nixon2012} but it has also been seen in the GRMHD simulations of \citet{Kaaz2023}.    

Disk tearing leads to shocks that dissipate energy and angular momentum leading to a burst of accretion with much more rapid angular momentum transport than in the non-tearing state \citep{Kaaz2023}.  Mass then accumulates as it is resupplied by accretion from larger radii, leading to a quasi-periodic cycle of accretion outbursts due to tearing that could explain some RNTs \citep{Raj2021}.  The limited GRMHD simulations of tearing to date \citep{Kaaz2023} are --  not surprisingly -- significantly less periodic than SPH simulations \citep{Raj2021}; this is important in the context of understanding the timing of RNTs.   

The exact criterion for disk tearing is somewhat uncertain and may differ between the bending and diffusive regimes of warp propagation.   For concreteness we focus on the criterion of \citet{Nealon2015} who consider the diffusive regime and estimate when the Bardeen-Petterson solution of an aligned inner disk and misaligned outer disk ceases to be valid because differential precession produces a sufficiently nonlinear warp.  They find that the disk tears at a radius
\begin{equation}
R_{\rm tear} \sim f_{\rm tear} \left(\frac{4 a_\bullet}{3 \alpha h}\right)^{2/3} \Rg \sim 5.2 \, \frac{f_{\rm tear,0.2} \, a_\bullet^{2/3}} {\alpha_{0.1}^{2/3} h_{0.1}^{2/3}} \, \Rg
\label{eq:Rtear}
\end{equation}
where $h \equiv H/R = 0.1 h_{0.1}$ is the dimensionless disk scale-height, $\alpha = 0.1 \alpha_{0.1}$ is the usual dimensionless viscosity (in the non-tearing state), $a_\bullet$ is the dimensionless black hole spin, and we have assumed an order unity disk-black hole misalignment angle (this latter assumption is made throughout this section).  The factor $f_{\rm tear}$ is included to capture the uncertainty in the estimate of $R_{\rm tear}$ in the following results.   In the GRMHD simulations of \citet{Kaaz2023} with a $65^\circ$ tilt, $h \sim 0.02$, $a_\bullet = 0.9375$, $\alpha \sim 0.1$.  They find $R_{\rm tear} \sim 10-20 \, \Rg$ which motivates our scaling to  $f_{\rm tear} = 0.2 f_{\rm tear, 0.2}$ above.

In models of disk tearing, the recurrence time of the instability is plausibly set by the viscous time, $t_{\rm v} = (R_{\rm tear}^3/G\MBH)^{1/2} \alpha^{-1} h^{-2}$ of the ambient disk at the tearing radius, i.e., the time to refill the disk that is rapidly accreted during the tearing event
\begin{equation}
t_{\rm rec,tear} \sim t_{\rm v} \approx16 \, {\rm hr} \, f_{\rm tear, 0.2}^{3/2} \alpha_{0.1}^{-2} h_{0.1}^{-3} a_\bullet  M_{\bullet, 6}
\label{eq:trectear}
\end{equation}
where $M_{\bullet} = M_{\bullet, 6} \, 10^6 M_\odot$.   The duration of the flare $t_{\rm fl}$ is less certain because it is set by the efficiency of nozzle shocks dissipating the orbital energy and angular moment.  \citet{Kaaz2023} quantify the angular momentum transport in terms of an effective $\alpha$ due to shocks and find $\alpha_{\rm eff} \equiv 10 \, \alpha_{\rm eff, 10} \sim 10$ in their simulations; this suggest a duty cycle for the flare of 
\begin{equation}
 \mathcal{D} = \frac{t_{\rm fl}}{t_{\rm rec}} \sim 1 \% \, \frac{\alpha_{0.1}}{\alpha_{\rm eff, 10}}
 \label{eq:Dtear}
\end{equation}
\citet{Kaaz2026} find a somewhat larger duty cycle in their simulations (see their Fig. 2) but they have probably not simulated a full viscous time of the underlying disk.   Overall, we do not think that the dependence of the dissipation and angular momentum transport during tearing is sufficiently well studied to be confident if/how Eq.~\eqref{eq:Dtear} depends on disk parameters.  The duty cycle prediction is thus not currently robust.  By contrast, the flare energy is somewhat better determined because it is set by the total mass accumulated from the background accretion during the recurrence time, per the arguments leading to Eq.~\ref{eq:E_fl_LQ_t_rec_gen_1}
\begin{multline}
    E_{\rm fl} \sim \eta \dot M c^2 t_{\rm rec} = \frac{\eta_{\rm fl}(1-f_{\rm Q})}{\eta_{\rm Q,eff}} L_{\rm Q} t_{\rm rec} \sim \\
    10^{48} {\rm erg} \, \eta_{0.1} \dot m_{0.1} M_{\bullet,6} \pfrac{t_{\rm rec}}{1\,\rm d}
\label{eq:E_fl_LQ_t_rec_gen}
\end{multline}
where $\eta = 0.1 \eta_{0.1}$ is the radiative efficiency and we have normalized the accretion rate to the Eddington rate using $\dot m = \dot M/\dot M_{\rm Edd}$ and $L_{\rm Edd} = 0.1 \dot M_{\rm Edd} c^2$.   The flare accretion rate is given by $\dot M_{\rm fl} \sim \dot M/\mathcal{D}$, which sets the resulting flare luminosity.   

\section{Radiation Pressure Unstable Disks}
\label{sec:rad}

In the previous two sections we did not specify what sets the vertical thickness of the disk.  Here we assume that the disk is supported by a combination of radiation pressure and magnetic pressure.  When the radiation pressure scale-height $h_{\rm rad}$ is smaller than the magnetic scale-height (which corresponds to lower surface densities and lower accretion rates), we assume that the disk is stabilized by magnetic pressure support with a typical aspect ratio $h \equiv H/R_{\rm d} = h_{\rm c}$ ($R_{\rm d}$ is the local radius in the disk and `c' denotes cold, i.e., the thinner disk state).  When $h_{\rm rad} > h_{\rm c}$, i.e., when the radiation pressure scale-height exceeds $h_{\rm c}$, radiation pressure dominates, and we assume that the disk is thermally and viscously unstable. In detail, $h_{\rm c}$ may depend on other parameters of the system ($\MBH$, $R_{\rm d}$, accretion rate, etc.). This is, however, uncertain and depends on, e.g., the saturation of magnetic fields in radiation-dominated accretion disks.   We intentionally consider a simple phenomenological model parameterized by a constant value of $h_{\rm c}$. This captures the essence of radiation pressure unstable disks while not tying us to a specific form of the uncertain magnetic stress in disks.   We also note that a roughly constant value of $h_{\rm c} \sim 0.1$ is specifically motivated by the MRI saturation model explored in \citet{Begelman2007} (see, e.g., their Eq.~19).\footnote{\citet{Begelman2007} assume that the stress does not track the radiation pressure when the radiation pressure exceeds their estimate of the magnetic pressure; their models are thus always thermally and viscously stable \citep{Lightman74,Piran_78}.  We assume, more akin to \citet{Kaur2023}, that disks are only stabilized by magnetic fields at small scale-heights but are unstable due to a stress that scales with radiation pressure for larger scale-heights.}   

The transition from stable magnetically supported disks for $h_{\rm rad} < h_{\rm c}$ to unstable radiation supported disks for $h_{\rm rad} > h_{\rm c}$ occurs at maximal disk surface density $\Sigma_{\rm max}$.
We can estimate $\Sigma_{\rm max}(h_{\rm c})$  
by assuming radiation pressure support and an $\alpha$-viscosity prescription. Equating the viscous heating rate per unit area, $F = (9/8)\,\alpha \Sigmad H^{2}\Omega_{\rm k}^{3}$ to the flux radiated by a radiation-pressure supported column, $F = c\,\Omega_{\rm k}^{2} H/\kappa$, we find
\begin{multline}
    \Sigma_{\rm max} = \frac{8}{9 \kappa}\,\frac{1}{\beta_{\rm k}\,\alpha\,h_{\rm c}} \simeq \\
    830 \, {\rm g \, cm^{-2}} \, (\alpha_{0.1} h_{\rm c,0.1})^{-1} (R_{\rm d}/10\Rg)^{1/2} \,,
    \label{eq:sigma_max}
\end{multline}
where $\kappa$ is the opacity (dominated by electron scattering, $\kappa_{\rm es} \approx 0.34 \, \rm cm^{2} \, g^{-1}$) and $\beta_{\rm k} \equiv v_{\rm k}/c = \sqrt{\Rg/R_{\rm d}}$.

The maximal disk mass prior to the onset of instability, interior to $R_{\rm d}$, is roughly
\begin{equation} \label{eq:Md_crit}
    m_{\rm d,c} \approx \pi R_{\rm d}^2 \Sigma_{\rm max} \approx 3 \times 10^{-6} \, {\rm M_\odot} \, \pfrac{R_{\rm d}}{10 \Rg}^{5/2} \frac{M_{\bullet,6}^2}{\alpha_{0.1} h_{\rm c,0.1}} \,,
\end{equation}
valid up to a factor of order unity, which depends on the functional form $\Sigmad(r<R_{\rm d})$.

For $h \gtrsim h_{\rm c}$, the disk becomes unstable, transitioning to the hot, advectively cooled branch, where the disk rapidly accretes on the viscous time, setting the duration of the associated flare
\begin{equation}
    t_{\rm fl} = t_{\rm v,hot} = \Omega_{\rm k}^{-1} \alpha^{-1} h_{\rm hot}^{-2} \,,
\end{equation}
where $h_{\rm hot} > h_{\rm c}$, and we fiducially consider $h_{\rm hot} = 0.3$ \citep{Abramowicz_88}. 
The accreted disk powers a flare of energy $E_{\rm fl} \approx \eta m_{\rm d,c} c^2$ and luminosity $L_{\rm fl} \approx E_{\rm fl}/t_{\rm fl}$.


The disk evolves through the instability limit-cycle repeatedly over a recurrence time $t_{\rm rec}$. In the limit where $R_{\rm d} < R_{\rm d,out}$, the recurrence time is dominated by the viscous time spent on the cold branch (Eq.~\ref{eq:trec}), as it approaches the instability limit $h_{\rm rad} = h_{\rm c}$
\begin{equation}
    t_{\rm rec} \gtrsim t_{\rm v,c}=\Omega_{\rm k}^{-1} h_{\rm c}^{-2} \alpha^{-1} \approx 1.8 {\, \rm d} \pfrac{R_{\rm d}}{10 \Rg}^{3/2}  \frac{M_{\bullet,6}}{\alpha_{0.1} h_{\rm c,0.1}^2} \,.
\end{equation}
The flare duty cycle is approximately the ratio of the cold and hot branch viscous times, i.e.,
\begin{equation}
    \mathcal{D} = \frac{t_{\rm fl}}{t_{\rm rec}} \approx \pfrac{h_{\rm c}}{h_{\rm hot}}^{2} \approx 10\% \, \pfrac{h_{\rm c,0.1}}{h_{\rm hot,0.3}}^2 \,,
    \label{eq:dutycycle}
\end{equation}
where we assume here that the dimensionless stress $\alpha$ is the same on the hot and cold branches.  

The flare energy and luminosity may be expressed in terms of $t_{\rm rec}$
\begin{equation}
    E_{\rm fl} = 2\times 10^{47} \, {\rm erg}\, \eta_{0.1} \alpha_{0.1}^{2/3} h_{\rm c,0.1}^{7/3} M_{\bullet,6}^{1/3} \pfrac{t_{\rm rec}}{\rm 1\, d}^{5/3} \,,
    \label{eq:Efl}
\end{equation}
and the luminosity, $L_{\rm fl} = L_{\rm Edd} (2\eta/9h_{\rm c}) h_{\rm hot}^2 (R_{\rm d}/\Rg)$, or expressed in terms of $t_{\rm rec}$
\begin{multline} \label{eq:L_fl}
    L_{\rm fl} \approx 0.2 \, L_{\rm Edd} \, \eta_{0.1} h_{\rm c,0.1}^{-1} h_{\rm hot,0.3}^2 \pfrac{R_{\rm d}}{10 \Rg} \approx \\
    2\times10^{43} \, {\rm erg \, s^{-1}} \, \eta_{0.1} \alpha_{0.1}^{2/3} h_{\rm c,0.1}^{1/3} h_{\rm hot,0.3}^2 M_{\bullet,6}^{1/3} \pfrac{t_{\rm rec}}{\rm 1\, d}^{2/3} \,.
\end{multline}

Eq.~\eqref{eq:Efl} for the flare energy is a version of the more general Eq.~\eqref{eq:E_fl_LQ_t_rec_gen}.  In radiation unstable disks the instability sets in when $\Sigma = \Sigma_{\rm max}$: setting $\dot M = 3 \pi \nu \Sigma_{\rm max} = 3 \pi \alpha h^2 R_{\rm d}^2 \Omega_{\rm k} \Sigma_{\rm max}$ in Eq.~\eqref{eq:E_fl_LQ_t_rec_gen} and using Eq.~\eqref{eq:sigma_max} produces an additional factor $\propto R_{\rm d} \propto t_{\rm rec}^{2/3}$, leading from equation Eq.~\eqref{eq:E_fl_LQ_t_rec_gen} to Eq.~\eqref{eq:Efl}.

\begin{figure}
    \centering
    \includegraphics[width=\linewidth]{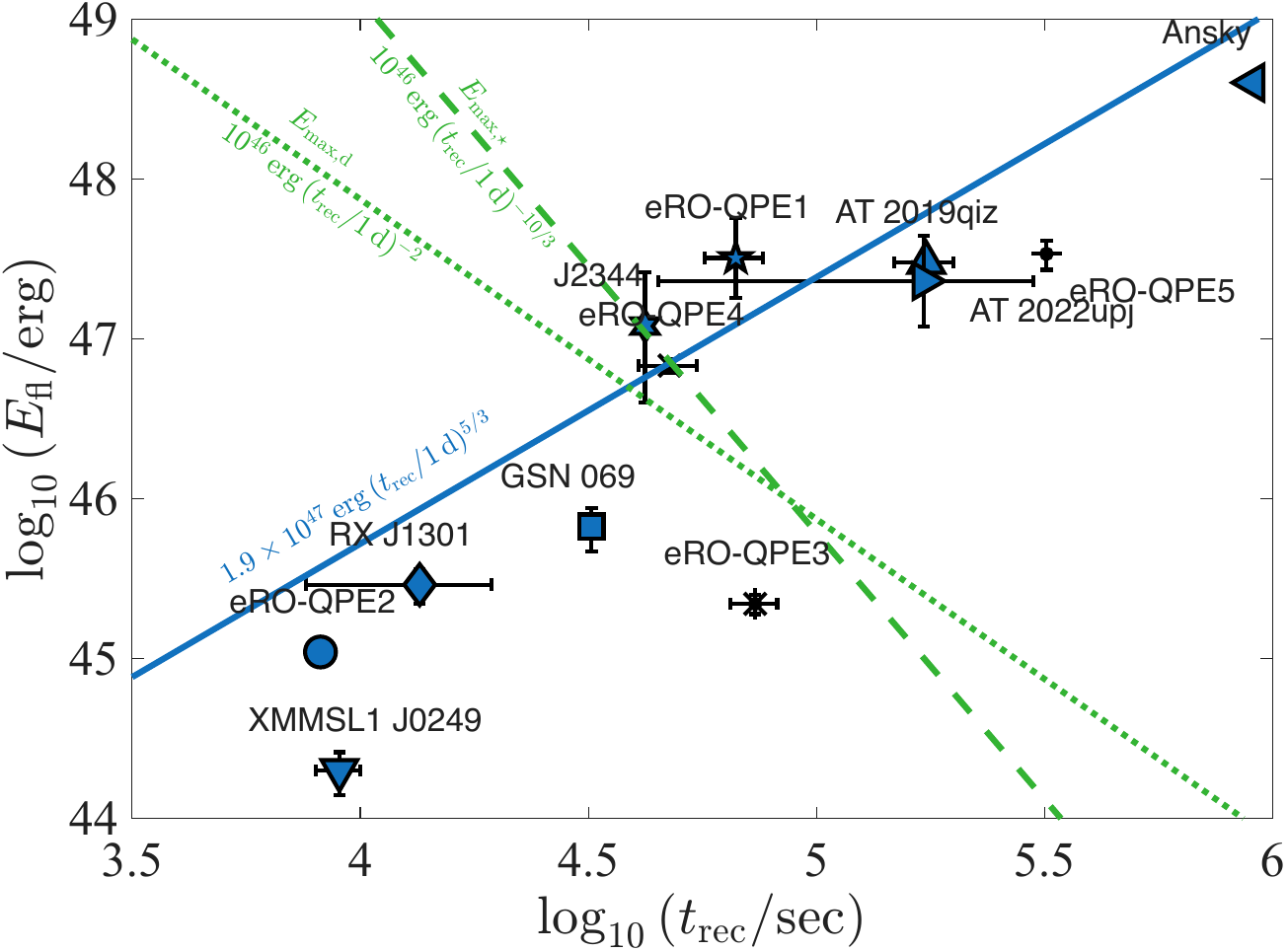}
    \includegraphics[width=\linewidth]{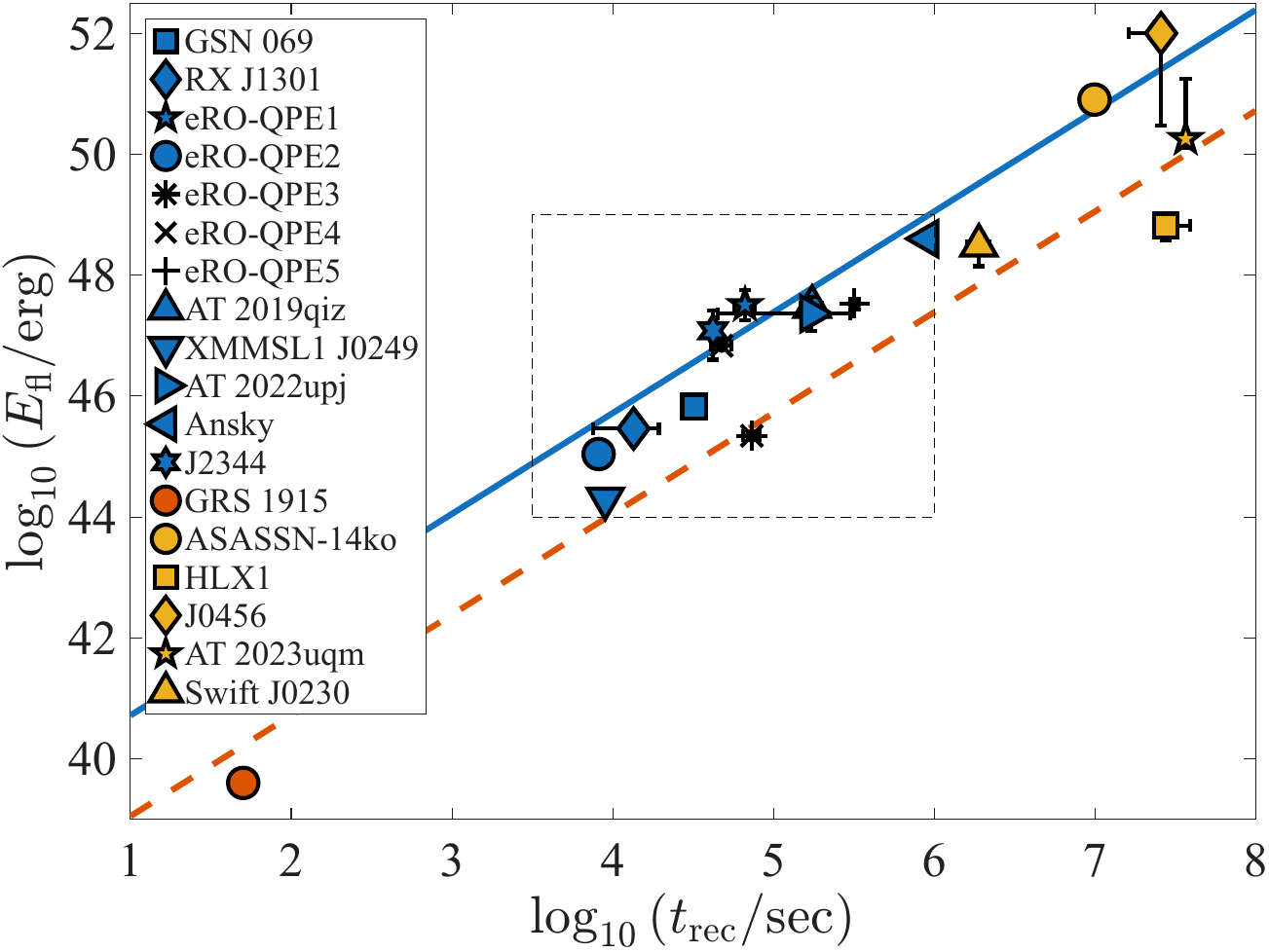}
    \caption{
    {\it Top}: Flare energy for QPE sources vs recurrence time.   The blue line is the flare energy for radiation pressure unstable disk models while the green lines are  estimates of the maximum flare energy produced by EMRI-disk collisions (the shocked disk and the shocked stellar debris; see Appendix \ref{sec:EMRIapp}).   EMRI-disk collisions cannot explain the energetics of the longest recurrence time QPEs; these same sources are the ones with more erratic timing and $E_{\rm fl} \sim L_{\rm Q} t_{\rm rec}$ in Figure \ref{fig:E_fl_vs_E_Q}, consistent with disk instability models.   By contrast, EMRI-disk collisions can explain the energetics of the shorter recurrence time QPE systems.   These same systems are the ones with more regular timing and $E_{\rm fl} \ll L_{\rm Q} t_{\rm rec}$ in Figure \ref{fig:E_fl_vs_E_Q}, more challenging to understand in disk instability models.   {\it Bottom}: The galactic X-ray binary GRS 1915 in the heartbeat state, optically selected RNT ASASSN-14ko and X-ray selected RNT eRASSt J045650.3 lie on the same correlation between flare energy and recurrence time as QPEs, consistent with disk instability origin.}
    \label{fig:Eflare}
\end{figure}

The top panel of Fig.~\ref{fig:Eflare} shows the flare energy of QPE sources as a function of recurrence time compared to Eq.~\eqref{eq:Efl}. We see that the simple analytic estimate for the flare energy in radiation unstable disks with $h_{\rm c} \sim 0.1$ does a remarkably good job of explaining the energetics of QPE sources as a function of recurrence time.  Indeed, $E_{\rm fl} \propto t_{\rm rec}^{5/3}$ as a fit to the QPE data was noted previously by \citet{Mummery2026} -- Eq.~\eqref{eq:Efl} provides a potential explanation for this observational finding.  The same cold-disk scale-height $h_{\rm c} \sim 0.1$ is compatible (Eq.~\ref{eq:dutycycle}) with the $\sim 10 \%$ duty-cycle observed in QPEs \citep{Linial2025}.

Fig.~\ref{fig:Eflare} also shows two upper limits to the flare energy produced in stellar EMRI collisions with an accretion disk, one associated with star-disk collisions and the other with stellar debris-disk collisions (see Appendix \ref{sec:EMRIapp} for derivations; we assume here one flare per orbit). Both EMRI flare upper limits can comfortably explain the energetics of shorter recurrence time QPEs but dramatically underpredict the flare energies for systems with recurrence times $\gtrsim $ a day or so.  
The EMRI-disk flare energies are $\propto M_{\rm d}$, the disk mass the star is colliding with.  In Fig.~\ref{fig:Eflare} we assumed $M_{\rm d} = 0.25 M_\odot$, motivated by the association of QPEs with TDEs. This is particularly well motivated for AT 2019qiz and AT 2022upj, two optically selected TDE candidates followed by QPEs.   We cannot rule out larger disk masses in \textit{Ansky} and eRO-QPE1, but the discrepancy in Fig.~\ref{fig:Eflare} is so large it is unlikely this alone can resolve the tension with EMRI models at large recurrence times.

Fig.~\ref{fig:E_fl_vs_E_Q} shows that in a number of QPE sources (e.g., AT 2019qiz and AT 2022upj), the connection between flare energy and quiescent luminosity is consistent with that expected in a disk instability model, while in others (e.g., eRO-QPE2, GSN 069) it is not. Comparing Figs.~\ref{fig:E_fl_vs_E_Q} and \ref{fig:Eflare} shows that the observed systems roughly sort themselves into two classes:   longer recurrence time sources whose flare energies are not consistent with EMRI collision models and whose ratio $E_{\rm fl}/L_{\rm Q} t_{\rm rec}$ suggests disk instability, and shorter recurrence time sources whose flare energies are consistent with EMRI collision models and whose ratio $E_{\rm fl}/L_{\rm Q} t_{\rm rec}$ is not readily consistent with disk instability.   This suggests that there may be two distinct sources of QPEs, a point to which we return in \S \ref{sec:disc}.

The bottom panel in Fig.~\ref{fig:Eflare} expands the range of systems we consider as possible recurring flares from unstable disks, by including the heartbeat state of the Galactic X-ray binary GRS 1915 and long-period repeating sources.  We show the theoretical prediction from Eq.~\eqref{eq:Efl} for $\MBH = 10$ (dashed-red) and $10^6 M_\odot$ (solid blue):   GRS 1915 and ASASSN-14ko are consistent with the same $t_{\rm rec}^{5/3}$ scaling suggested by the QPE sources, as is eRASSt J045650.3‒203750.    By contrast, the off-nuclear repeating transient HLX-1 lies well below the scaling suggested by QPE sources (even when accounting for its lower black hole mass, $\MBH \approx 10^4 \, \rm M_\odot$).
The unstable disk interpretation in Figure \ref{fig:Eflare} is standard for GRS 1915 but it is remarkably suggestive that GRS 1915 sits on the same correlation of $E_{\rm fl}$ and $t_{\rm rec}$ as QPE sources (scaled per theory for black hole mass, i.e., $E_{\rm fl}\propto \MBH^{1/3}$).   By contrast, ASASSN-14ko has typically been interpreted as a repeating partial TDE candidate \citep{Payne2023}; we return to the unstable disk interpretation in \S \ref{sec:14ko}.

In an externally fed disk, where mass is supplied to smaller radii at rate $\dot{M}$ from larger radii, the recurrence time of the disk instability is determined by the radial location where the disk reaches a surface density of $\Sigma_{\rm max}$.  Assuming our constant value of $h_{\rm c}$ on the cold branch $\Sigmad \propto R_{\rm d}^{-1/2}$ while $\Sigma_{\rm max} \propto R_{\rm d}^{1/2}$ (Eq.~\ref{eq:sigma_max}).  The two are equal at the instability radius $R_{\rm inst}$ given by
\begin{equation} \label{eq:Rinst}
    R_{\rm inst} \simeq 15 \, \Rg \, h_{\rm c,0.1}^{-1} \, \pfrac{\dot{M}}{0.1 \, \dot{M}_{\rm Edd}} 
\end{equation}
where $\dot M_{\rm Edd} = L_{\rm Edd}/0.1 c^2$.   We stress that Eq.~\eqref{eq:Rinst} applies both to a truly constant accretion rate disk (time-averaged), or to a slowly time-evolving disk, like a viscously spreading TDE model, so long as the outer edge of the latter is $\gtrsim R_{\rm inst}$.  
If we require $R_{\rm inst} \gtrsim 6 R_{\rm g}$ (i.e., exterior to the ISCO) Eq.~\eqref{eq:Rinst} shows that radiation pressure unstable disks should only occur for 
$\dot  M/\dot M_{\rm Edd} \gtrsim 0.04 \, h_{\rm c,0.1}.$

The instability is also suppressed above a certain accretion rate. At a given radius $R_{\rm d}$, this occurs when $G \MBH \dot{M}/R_{\rm d} \gtrsim L_{\rm Edd}$, i.e., when the locally dissipated energy is super-Eddington. At this point the disk is geometrically thick, and radial advection of energy stabilizes the disk against radiation pressure instabilities \citep{Abramowicz_88}. In practice then, QPEs should occur only for a relatively narrow range of quiescent (non-flaring) disk luminosities
\begin{equation}
{\rm QPEs:} \ \ \  0.04 \, h_{\rm c,0.1} \, \lesssim L_{\rm Q}/L_{\rm Edd} \lesssim 0.3-0.5
\label{eq:Lunstable}
\end{equation}
where the upper limit is uncertain at the factor of $\mathcal{O}(1)$ level and reflects the onset of radial energy advection.  We stress again that the upper limit here is best interpreted as a {\em local statement}, i.e., if the inner disk is stabilized by advection the outer disk can still be radiation pressure unstable because the locally generated luminosity $\propto R_{\rm d}^{-1}$ and can satisfy Eq.~\eqref{eq:Lunstable} at large radii.   

Eq.~\eqref{eq:Rinst} shows that instability radii of order $\sim 10 R_g$ -- as required by Fig.~\ref{fig:trec} -- are consistent with $\dot M \sim \, 0.1 h_{\rm c,0.1} \dot M_{\rm Edd}$.   This is to within a factor of few of the quiescent accretion rates estimated in eRO-QPE2, GSN 069, and AT2019qiz, the QPE systems where observational quiescent accretion rate estimates are available.  This suggests a rough consistency between the accretion rates and recurrence times in these systems in the disk instability model.  In GSN 069 the QPEs occur only when the quiescent disk luminosity is below a critical value of $\sim 0.3 L_{\rm Edd}$.   In a disk instability interpretation, this could be because at higher luminosities the disk becomes stabilized by radial advection of energy.  Although we have described some consistency between radiation unstable disks and aspects of eRO-QPE2 and GSN 069 in this section, overall we somewhat disfavor this interpretation because of their regular timing and low values of $E_{\rm fl}/L_{\rm Q} t_{\rm rec}$ shown in Fig.~\ref{fig:E_fl_vs_E_Q}; see \S \ref{sec:disc} for more discussion. We also note that the quiescent luminosities of ASASSN-14ko and AT 2022upj are similar in Eddington units to that of GSN 069,  so it is not clear that a single value $L_{\rm Q}/L_{\rm Edd}$ could describe an observational threshold for RNT behavior.  

At fixed black hole mass, Eqs.~\eqref{eq:trec}, \eqref{eq:Rinst}, imply that higher accretion rates produce longer recurrence times, and vice-versa.   This dependence, together with the secular evolution of $\dot M$ expected in TDE sources, motivates considering how the recurrence time might evolve as a function of time in the presence of a time-evolving disk.    

\section{Recurrence Time Evolution in Generic Viscously Evolving Disks}
\label{sec:trecevol}

The instability recurrence time itself $t_{\rm rec}$ evolves with time as the disk's mean properties change over timescales much longer than $t_{\rm rec}$. 
In radiation pressure unstable disks, combining Eqs.~\eqref{eq:trec} and \eqref{eq:Rinst} yields
\begin{equation}
    t_{\rm rec, rad} \approx 10^2 \, {\rm d} \, h_{\rm c,0.1}^{-7/2} \alpha_{0.1}^{-1} M_{\bullet,6} \pfrac{\dot{M}}{\MdotEdd}^{3/2} \,,
    \label{eq:trec2}
\end{equation}
and
\begin{equation}
    \frac{dt_{\rm rec, rad}}{dt} = \frac{3}{2} \frac{t_{\rm rec, rad}}{t} \frac{d\ln{\dot{M}}}{d\ln{t}} \,.
    \label{eq:trecevolrad}
\end{equation}

For disk tearing the recurrence time is given by Eq.~\eqref{eq:trectear} leading to 
\begin{equation}
    \frac{dt_{\rm rec, tear}}{dt} = - 3 \frac{t_{\rm rec, tear}}{t} \frac{d\ln{h}}{d\ln{t}} \,.
    \label{eq:trecevoltear}
\end{equation}

For a  radially extended disk with an outer radius $\gtrsim \{R_{\rm inst},R_{\rm tear}\}$, the  dynamics at large radii can change the accretion rate of the inner disk; these changes are communicated on a viscous timescale to smaller radii. 
For radiation unstable disks, the recurrence time can either increase or decrease in time, depending on the sign of $d \ln \dot M/d \ln{t}$, while in the case of disk tearing the recurrence time evolution is driven by $d \ln h/d \ln{t}$.   We generically expect that the scale-height is a decreasing function of decreasing accretion rate ($d \ln h / d \ln \dot{M} > 0$), so that radiation instability and disk tearing predict \textit{opposite} evolution of the recurrence time with accretion rate.  

In the specific case of TDEs, after the bulk of the disrupted star's mass has returned to the SMBH, the accretion rate decreases over time.   In radiation unstable disks, one would expect that at late times the recurrence time should decrease as the accretion rate drops (Eq.~\ref{eq:trecevolrad}), with instability shutting off when the accretion rate declines below $\dot  M \sim 0.04 \, h_{\rm c,0.1} \, \dot M_{\rm Edd}$ (corresponding to $R_{\rm inst} \lesssim R_{\rm isco}$, Eq.~\ref{eq:Rinst}).   By contrast, disk tearing likely predicts that at late times the recurrence time should increase as the scale-height drops in response to a decreasing accretion rate (Eq.~\ref{eq:trecevoltear}); presumably tearing will stop when the disk warp decreases sufficiently though the exact condition is uncertain.

Although the above predictions are instructive of the phenomenology of recurrence time evolution, the TDE case is potentially more subtle than suggested by the reasoning in this section because of the presence of fallback that continuously supplies mass to the disk at smaller radii. We now consider this regime.

\section{Accumulation vs. Accretion in TDEs}
\label{sec:accum}
The  analysis  of the recurrence time evolution in the previous section was predicated on accretion secularly evolving on a viscous time set at radii exterior to the instability location.   This is {\em a priori} not necessarily true in TDEs, for two reasons.   The first is that the entire disk can be initially compact in TDEs, particularly for high mass BHs, and so in principle the entire disk can be unstable (rather than there being a separate stable disk at larger radii).   Second, if the viscous time of the disk formed by the TDE debris is sufficiently long, the disk material \textit{accumulates} rather than accretes, and viscous evolution of the disk is not the critical step setting the instability evolution.   This can lead to a qualitatively different regime of radiation pressure instability evolution in which the timescale to reach the unstable surface density $\Sigma_{\rm max}$ is set by the time to accumulate the material at the fallback rate, rather than by the quasi-steady condition $\Sigma(\dot M) \simeq \Sigma_{\rm max}$ that lead to Eq.~\eqref{eq:Rinst}.   This accumulation limited regime is in fact the prediction of models in which radiation pressure unstable disks in TDEs collapse to the gas pressure dominated branch \citep{Shen2014,Piro2025,Lu_22}.    The reason is that the viscous time on the gas pressure dominated branch is extremely long.   In this section we assess whether the phenomenological models of radiation pressure dominated disks with parameters scaled to QPE observations per \S \ref{sec:rad} are in the regime where accretion or accumulation sets the instability properties.   The key difference relative to the gas pressure dominated disk work of \citet{Shen2014,Piro2025} is that we assume that the cold stable disk phase is magnetically supported with $h_{\rm c} \sim 0.1$ because these are the disk conditions needed to explain QPE energetics (Eq.~\ref{eq:Efl} and Fig.~\ref{fig:Eflare}).   This leads to a much shorter viscous time.
Because the condition for disk tearing is {\em not} a critical surface density there is no analogous consideration for the disk tearing regime (to the best of our knowledge) so this section focuses primarily on radiation pressure unstable disks.   

In a parabolic TDE, the star is disrupted when it enters the tidal radius, $\lesssim \rtidal = R_\star (M_\bullet/m_\star)^{1/3}$.   The physics of disk formation in TDEs is not fully understood, but angular momentum conservation implies a characteristic radius of disk formation
\begin{equation} \label{eq:R_circ}
    r_{\rm circ} = 2 \rtidal = 94 \, \Rg \, M_{\bullet,6}^{-2/3} m_{\star,1}^{0.47} \,,
\end{equation}
where we assume that the star follows the mass-radius relation, $R_\star \propto m_\star^{0.8}$.     

The marginally bound stellar debris falls back towards the BH at a rate that depends primarily on the black hole mass
\begin{equation}
    \dot{M}_\mathrm{fb}=\frac{m_\star}{3t_\mathrm{fb}}\left(\frac{t}{t_\mathrm{fb}}\right)^{-5/3} \,.
    \label{eq:Mdot fb}
\end{equation}
for $t\gtrsim t_\mathrm{fb}$, where numerical simulations give \citep{Bandopadhyay2024} 
\begin{equation}
     t_\mathrm{fb}\simeq 30 {\rm d} \, M_{\bullet,6}^{1/2} 
     \label{eq:tfb} \,.
\end{equation}
The fallback rate is initially super-Eddington for BHs with masses $M_\bullet \lesssim {\rm 3} \times 10^7 M_\odot$, and first becomes sub-Eddington at a time
\begin{equation}
    t_\mathrm{Edd}\simeq1.7 \, {\rm yr} \, M_{\bullet,6}^{-2/5} m_{\star,1}^{3/5}.
    \label{eq:tedd_fb}
\end{equation}
We restrict ourselves to times $\gtrsim t_{\rm Edd}$ because at early times, the inefficient cooling  at super-Eddington fallback rates suppresses disk formation and likely results in substantial outflows, implying that most of the disk mass accumulates around $t_{\rm Edd}$. Moreover, even if the gas is able to circularize and accrete when $t < t_{\rm Edd}$, the accretion rate will be super-Eddington and thus the disk will be geometrically thick, stabilized by advection (e.g., Eq.~\ref{eq:Lunstable}) and less likely to tear (Eq.~\ref{eq:Rtear}). We also note that for $M_{\bullet} \gtrsim 5\times 10^5 \, {\rm M_\odot}  \,m_{\star,1}^{0.7} h_{\rm c,0.1}^{3/2}$, the entire disk is initially in the radiation-pressure unstable regime at time $t\approx t_{\rm Edd}$, with $r_{\rm d,0} \approx r_{\rm circ} \lesssim R_{\rm inst}$ (Eq.~\ref{eq:R_circ}, \ref{eq:Rinst}). 
Focusing on the fiducial case of $\MBH \simeq 10^6 \, \rm M_\odot$, we consider $R_{\rm d} \approx r_{\rm circ}$ as the instability radius in what follows.

At sufficiently late times $\gtrsim t_{\rm Edd}$ the accretion rate will be sub-Eddington and the disk outer radius will be exterior to the instability radius.   In this regime, the analysis of \S \ref{sec:trecevol} for the recurrence time evolution holds.    At earlier times $\sim t_{\rm Edd}$ when the disk is forming and the accretion rate is of order Eddington the dynamics is more subtle and is sensitive to exactly how the disk assembles.  We consider one possibility here in which the thin disk assembles via accumulation of sub-Eddington fallback at times $\gtrsim t_{\rm Edd}$.  This is uncertain but physically plausible and provides the maximum difference relative to the pure spreading disk results in \S \ref{sec:trecevol}.

The key timescales to understand unstable TDE disk evolution in the fallback regime are the viscous times on the hot and cold branch, compared to the 
time it takes to accumulate a mass $m_{\rm d,c}$ at the circularization radius $t_{\rm accum} \equiv m_{\rm d,c}(R_{\rm d} = r_{\rm circ})/\dot M_{\rm fb}$.   As argued above, for BHs with $M_\bullet \lesssim 3 \times 10^7 M_\odot$ the relevant accumulation time is  when the fallback rate has reduced to below Eddington (this is because early-time circularization is inefficient due to the lack of cooling at super-Eddington fallback rates), i.e., 
\begin{equation}
t_{\rm accum}(r_{\rm circ}) \simeq 11 \, {\rm days} \,  \frac{m_{\star,1}^{1.2}}{M_{\bullet,6}^{2/3} \alpha_{0.1} h_{\rm c,0.1}} \left(\frac{\dot M_{\rm Edd}}{\dot M_{\rm fb}}\right)
\label{eq:taccum}
\end{equation}
where we took $R_{\rm d}=r_{\rm circ}$ to obtain $m_{\rm d,c}$ from Eq.~\eqref{eq:Md_crit}.   The viscous time on the cold branch evaluated at $r_{\rm circ}$ is
\begin{equation}
t_{\rm v,c}(r_{\rm circ}) \simeq 52 \, {\rm days} \,  \alpha_{0.1}^{-1} h_{\rm c,0.1}^{-2} m_{\star,1}^{0.7}.
\label{eq:tvisrcirc}
\end{equation}
The viscous time on the hot branch or the super-Eddington phase is a factor of $\sim 10$ shorter if $h_{\rm hot} \simeq 0.3$.   

Comparing Eqs.~\eqref{eq:taccum} and \eqref{eq:tvisrcirc}, we see that for $\dot M \sim \dot M_{\rm Edd}$, the viscous time on the cold branch is moderately longer than the time to accumulate an unstable disk with $\Sigma \sim \Sigma_{\rm max}$.   This is even more true at larger BH masses.   Using Eq.~\eqref{eq:Mdot fb}, the two timescales are equal at
\begin{equation}
t_{\rm crit} \sim 4.3 \ {\rm yr} \ h_{\rm c,0.1}^{-3/5}
\label{eq:tcrit}
\end{equation}
which is independent of viscosity and black hole mass.   For $t_{\rm Edd} \lesssim t \lesssim t_{\rm crit}$ the viscous time near the circularization radius where matter accumulates is long compared to the accumulation time.   The radiation pressure instability is thus accumulation limited with a recurrence timescale that {\em increases} in time as $\dot M_{\rm fb}$ decreases (Eq.~\ref{eq:taccum}).   For $t \gtrsim t_{\rm crit}$, by contrast, the viscous time near the circularization radius  is short compared the accumulation time and
the radiation pressure instability physics is set by the quasi-steady accretion solutions with a recurrence timescale that {\em decreases} in time as $\dot M_{\rm fb}$ decreases (Eq.~\ref{eq:trec2},  \ref{eq:trecevolrad}).  Detection of a recurrence time that increased by factors of several and then subsequently decreased would be a compelling signature of the transition between these two regimes. 

The hierarchy of timescales considered here is very different from the hierarchy in models in which the cold branch is supported by gas pressure.  The latter have $h_{\rm c} \ll 0.1$, which increases 
$t_{\rm v, c}$ relative to the values considered here, leading to $t_{\rm v,c} \gg t_{\rm accum}$.  The long viscous time on the cold branch implies that the rate-limiting-step in disk evolution is unambiguously the accumulation of a mass $m_{\rm d,c}$.   This leads to theoretical predictions of quasi-periodic bursts of accretion with increasing recurrence time due to the decreasing fallback rate, for $\sim 10^{2-3}$ years \citep{Shen2014,Piro2025}.   However, the collapse of the cold disk to the gas pressure supported branch is inconsistent with late-time the optical-UV plateau luminosities observed in TDEs \citep{Winter-Granic_26}.\footnote{\citet{Piro2025} argue that their models with collapse to the gas pressure dominated branch can explain the late-time optical-UV plateau luminosities.  We do not agree with this conclusion.  \citet{Piro2025}  interpret their one-zone model as implying a constant (large) accretion rate to small radii on the gas pressure-supported branch, which powers the luminosity they model.  However, the long viscous times on the gas pressure dominated branch means that the gas cannot in fact accrete to small radii, which leads to lower luminosities than they report.}
The observed plateau luminosities strongly favor larger values of $H/R$ than produced on the gas pressure supported branch, broadly consistent with the phenomenological `magnetically supported' models considered here.

Finally, the above arguments regarding the accumulation versus viscous evolution regimes can be applied to any disk fed at a typical radius $r_0$, generalizing beyond the TDE case. As before, the radiation pressure instability is accumulation limited when $t_{\rm v}(r_0)>t_{\rm accum}$, with the timescale ratio given by
\begin{multline}
    \frac{t_{\rm v}}{t_{\rm accum}} \approx
    450 \, h_{\rm c,0.1}^{-1} \pfrac{\dot{M}}{\MdotEdd} \pfrac{r_0}{\Rg}^{-1} \approx \\
    170 \,h_{\rm c,0.1}^{-1} \pfrac{r_0}{1 \, \rm au}^{-1} \pfrac{\dot{M}}{\rm M_\odot \, \rm yr^{-1}} \,.
\end{multline}
Depending on $r_0$ and $\dot{M}$, both timescale hierarchies are realizable. In the accumulation limited regime, $t_{\rm v}>t_{\rm accum}$, $t_{\rm rec} \propto \dot{M}^{-1}$, with the sign of $d t_{\rm rec}/dt$ opposite of the sign of $d \ln{\dot{M}}/d \ln{t}$. In the complementary regime, $t_{\rm v} < t_{\rm accum}$, $t_{\rm rec} \propto \dot{M}^{3/2}$, and $d t_{\rm rec}/dt$ follows the sign of $d \ln{\dot{M}}/d \ln{t}$.

\begin{deluxetable*}{llcccccl}
  \tabletypesize{\scriptsize}
  \tablecaption{Summary of RNT sources.\label{tab:qpe_summary}}
  \tablehead{
    \colhead{Source} & \colhead{Timing} & \colhead{$t_{\rm rec}$ (h)} & \colhead{$E_{\rm fl}$ (erg)} &
    \colhead{$E_{\rm fl}/E_{\rm Q}$} & \colhead{$\log(M_\bullet/M_\odot)$} &
    \colhead{$t_{\rm rec}/t_{\rm visc}(R_{\rm in})$} & \colhead{Notes}
  }
  \startdata
  GSN 069 & Regular & $8.9\pm0.5$ & $6.7\times10^{45}$\,\textsuperscript{a} & $0.009^{+0.014}_{-0.005}$ & $5.99\pm0.50$\textsuperscript{u} & $0.45^{+0.97}_{-0.31}$ & \parbox[t]{2.9cm}{\raggedright Correlated long/short recurrence intervals} \\
  RX J1301.9+2747 & Complex & $3.8\pm1.6$ & $(2.9\pm0.7)\times10^{45}$\,\textsuperscript{b} & $0.088^{+0.080}_{-0.035}$ & $6.65\pm0.42$\textsuperscript{u} & $0.038^{+0.073}_{-0.026}$ & \parbox[t]{2.9cm}{\raggedright Complex timing structure} \\
  eRO-QPE1 & Complex & $18.5\pm2.7$ & $3.2^{+2.5}_{-1.4}\times10^{47}$\,\textsuperscript{b} & $41^{+34}_{-20}$ & $5.78\pm0.55$ & $1.5^{+3.9}_{-1.1}$ & \parbox[t]{2.9cm}{\raggedright Evidence for $\sim$6\,d sinusoidal modulation} \\
  eRO-QPE2 & Regular & $2.272\pm0.015$ & $(1.1\pm0.2)\times10^{45}$ & $0.009^{+0.051}_{-0.008}$ & $4.96\pm0.54$ & $1.2^{+3.0}_{-0.9}$ & \parbox[t]{2.9cm}{\raggedright $t_{\rm rec}$ sets strong limits on stellar properties} \\
  eRO-QPE3 & \nodata & $20.40^{+0.25}_{-0.11}$ & $2.2\times10^{45}$\,\textsuperscript{b} & $>0.2$\textsuperscript{c} & $5.05\pm0.59$\textsuperscript{d} & $9^{+26}_{-7}$ & \parbox[t]{2.9cm}{\raggedright Quiescence undetected during QPEs} \\
  eRO-QPE4 & Complex & $13.2\pm1.9$ & $(6.8\pm0.7)\times10^{46}$\,\textsuperscript{b} & $0.071^{+0.014}_{-0.011}$ & $7.37\pm0.45$ & $0.028^{+0.052}_{-0.018}$ & \mbox{} \\
  eRO-QPE5 & Regular & $88.8\pm0.5$ & $(3.4\pm0.7)\times10^{47}$\,\textsuperscript{e} & $0.027^{+0.044}_{-0.016}$ & $7.45\pm0.52$\textsuperscript{f} & $0.16^{+0.36}_{-0.11}$ & \mbox{} \\
  AT\,2019qiz & Regular & $48\pm7$ & $(3.0\pm0.4)\times10^{47}$\,\textsuperscript{b} & $0.17^{+0.07}_{-0.05}$ & $6.24\pm0.48$\textsuperscript{u} & $1.4^{+2.8}_{-0.9}$ & \parbox[t]{2.9cm}{\raggedright $P_{\rm orb}(R_{\rm d,out}) \sim t_{\rm rec}$} \\
  XMMSL1 J0249 & \nodata & $\sim2.5$ & $\sim2\times10^{44}$\,\textsuperscript{g} & $\sim0.003$\textsuperscript{g} & $5.29\pm0.55$ & $0.6^{+1.6}_{-0.5}$ & \parbox[t]{2.9cm}{\raggedright Only $\sim$1.5 eruptions observed} \\
  AT\,2019vcb & \nodata & $8$--$312$ & $\gtrsim8\times10^{47}$\,\textsuperscript{h} & \nodata & $6.03\pm0.36$\textsuperscript{f} & \nodata & \parbox[t]{2.9cm}{\raggedright Single eruption (rise only)} \\
  AT\,2022upj & Complex & $48\pm35$\textsuperscript{i} & $2.3^{+2.1}_{-1.1}\times10^{47}$\,\textsuperscript{b} & $0.6^{+1.8}_{-0.4}$\textsuperscript{j} & $6.75^{+0.20}_{-0.26}$\textsuperscript{k} & $0.40^{+0.51}_{-0.31}$ & \parbox[t]{2.9cm}{\raggedright $P_{\rm orb}(R_{\rm d,out}) \sim t_{\rm rec}$} \\
  Ansky & $\dot{P} > 0$ & $252\pm7$ & $(4.0\pm0.4)\times10^{48}$\,\textsuperscript{e} & $4.7^{+5.8}_{-3.1}$ & $6.34\pm0.48$ & $6^{+12}_{-4}$ & \parbox[t]{2.9cm}{\raggedright $t_{\rm rec}$ doubled between 2024 and 2025} \\
  eRASSt J2344 & Complex & $11.70\pm0.10$ & $1.2^{+1.4}_{-0.8}\times10^{47}$\,\textsuperscript{b} & $<0.5$\textsuperscript{l} & $7.20\pm0.40$\textsuperscript{m} & $0.037^{+0.055}_{-0.022}$ & \parbox[t]{2.9cm}{\raggedright Crested eruptions} \\
  Swift J0230+28 & Complex & $530\pm80$\textsuperscript{x} & $(3.1\pm1.7)\times10^{48}$\,\textsuperscript{x} & $14^{+10}_{-8}$\textsuperscript{y} & $6.59\pm0.47$ & $7^{+13}_{-4}$ & \parbox[t]{2.9cm}{\raggedright Timescale between QPEs and RNTs; eruptions ceased} \\
  ASASSN-14ko & $\dot{P} < 0$ & $2765^{+31}_{-29}$ & $\sim8\times10^{50}$\,\textsuperscript{n} & $\sim2$\textsuperscript{n} & $\lesssim7.9$\textsuperscript{o} & $\gtrsim2$\textsuperscript{o} & \parbox[t]{2.9cm}{\raggedright $L_{\rm Q,bol}$ poorly constrained} \\
  HLX-1 & $\dot{P} > 0$ & $7680$\textsuperscript{p} & $(6.6\pm0.4)\times10^{48}$\,\textsuperscript{q} & $\sim10$\textsuperscript{q} & $4.26^{+0.28}_{-0.14}$\textsuperscript{k} & $2\times10^{4}$ & \parbox[t]{2.9cm}{\raggedright Off-nuclear IMBH} \\
  J0456 & $\dot{P} < 0$ & $7180\pm140$\textsuperscript{p} & $1.0\times10^{52}$\,\textsuperscript{r} & $\sim3$\textsuperscript{r} & $7.44\pm0.64$ & $13^{+49}_{-10}$ & \parbox[t]{2.9cm}{\raggedright Repeating partial TDE; complex timing} \\
  AT\,2023uqm & Regular & $10212\pm17$\textsuperscript{v} & $1.8\times10^{50}$\,\textsuperscript{v} & $<0.3$\textsuperscript{w} & $7.18\pm0.55$\textsuperscript{f} & $34^{+85}_{-24}$ & \parbox[t]{2.9cm}{\raggedright Repeating partial TDE; flare energy grows $\sim1.8\times$ per cycle} \\
  GRS 1915+105 & Regular & $0.0140\pm0.0009$ & $\sim4\times10^{39}$\,\textsuperscript{s} & $\sim0.2$\textsuperscript{s} & $1.09\pm0.07$\textsuperscript{t} & $56^{+10}_{-8}$ & \parbox[t]{2.9cm}{\raggedright Heartbeat; stellar-mass BH}
  \enddata
  \tablecomments{$t_{\rm rec}$ errors are the $1\sigma$ scatter of recurrence intervals where available. $E_{\rm fl}$ is the bolometric energy per eruption unless noted, and $E_{\rm Q}\equiv L_{\rm Q,bol}\,t_{\rm rec}$. $\log M_\bullet$ is from the $M$--$\sigma$ relation of \cite{Gultekin_09} unless noted; errors include the relation's coefficient uncertainties and 0.44\,dex intrinsic scatter. $t_{\rm visc}(R_{\rm in})=10^3\,6^{3/2}\,GM_\bullet/c^3$, i.e.\ the viscous time at $R_{\rm in}=6R_g$ for $\alpha(H/r)^2=10^{-3}$. Derived quantities are Monte Carlo medians with 16th--84th percentile errors; inputs without published uncertainties are held fixed, so those errors are underestimated.
    $^{\rm a}$Bolometric (blackbody) energy for the XMM4 epoch; no uncertainty published. $^{\rm b}$Not tabulated in the discovery paper; computed here as $E_{\rm fl}=\sqrt{2\pi}\,L_{\rm peak,bol}\,\sigma$ from the published bolometric peak luminosity and eruption width. $^{\rm c}$Lower limit: XMM-Newton quiescence upper limit, converted to bolometric with a 46\,eV disk. $^{\rm d}$\cite{2024ApJ...970L..23W} ($\sigma_\star=38\pm5$\,km\,s$^{-1}$); \cite{Arcodia_24} instead find $\sigma_\star\approx152$\,km\,s$^{-1}$, i.e.\ $\log M_\bullet\approx7.6$. $^{\rm e}$Published integrated energy; the band (bolometric or not) is not stated. $^{\rm f}$Host stellar-mass scaling, not $M$--$\sigma$. $^{\rm g}$Order of magnitude: band luminosities converted to bolometric with blackbody (flare, 165\,eV) and disk (quiescence, 75\,eV) models. $^{\rm h}$Lower limit: only the rise was observed; $t_{\rm rec}$ is constrained only to 8\,h--13\,d. $^{\rm i}$Mean and scatter of recurrence intervals spanning 0.5--3.5\,d. $^{\rm j}$$L_{\rm Q}$ from the pre-QPE Swift stack; quiescence is undetected during the QPEs, so this ratio is effectively a lower limit. $^{\rm k}$Disk/continuum fitting. $^{\rm l}$Upper limit: $L_{\rm Q}$ is the 0.2--10\,keV luminosity, a lower limit on $L_{\rm Q,bol}$. $^{\rm m}$Broad-line virial estimate; the [O\,\textsc{iii}]-based $M$--$\sigma$ proxy gives $\log M_\bullet\approx7.9$. $^{\rm n}$Rough UV/optical estimate, $L_{\rm peak}\times(t_{\rm rise}+\tau_{\rm decay})$; the ratio assumes $L_{\rm Q,bol}\sim4\times10^{43}$\,erg\,s$^{-1}$ for the AGN. $^{\rm o}$Upper limit. The host is a merger with two AGN nuclei 1.7\arcsec\ (1.4\,kpc) apart; the flares come from the NE nucleus \citep{Tucker2021}. The adopted $\log M_\bullet=7.86^{+0.31}_{-0.41}$ \citep{Payne_2021} is a weighted mean of bulge estimates that blend both nuclei and an H$\beta$ virial estimate from an outburst-epoch spectrum. No $\sigma_\star$ measurement exists, and $\log M_\bullet\approx7$ would give $t_{\rm rec}/t_{\rm visc}\approx14$. $^{\rm p}$Initial recurrence time: HLX-1, 320\,d in 2011 (rising to 455\,d by 2015); J0456, 299\,d between cycles 1 and 2. $^{\rm q}$0.3--10\,keV, not bolometric; the ratio uses the low-state luminosity, $\sim2\times10^{40}$\,erg\,s$^{-1}$. $^{\rm r}$Bolometric energy of cycle~1, excluding the faint phase; $L_{\rm Q}$ is the poorly constrained faint-phase luminosity. $^{\rm s}$Order of magnitude from the 3--18\,keV pulse amplitude ($\sim5\times10^{38}$\,erg\,s$^{-1}$ over $\sim$15\,s) and the cycle-averaged luminosity. $^{\rm t}$Dynamical mass \cite{Reid_14}. $^{\rm u}$Disk/continuum-fit masses: GSN 069, $\log M_\bullet\approx5.6$ (AGNSED) to 6.3--6.6 (OPTXAGNF); RX J1301.9+2747, 5.3--6.5; AT\,2019qiz, $6.3^{+0.3}_{-0.2}$. $^{\rm v}$Rest-frame period ($z=0.238$; observed $526.75\pm0.87$\,d), with $\dot{P}$ consistent with zero. $E_{\rm fl}$ is that of the first ZTF flare; successive flares grow by $\approx1.8\times$, to $\approx1.8\times10^{51}$\,erg for the latest. Energies follow from the published mass loss (0.01--0.1\,$M_\odot$) for a radiative efficiency of 0.01 \citep{Wang_2025}. $^{\rm w}$Upper limit: $L_{\rm Q}=(1.8\pm0.5)\times10^{43}$\,erg\,s$^{-1}$ is the stacked quiescent X-ray luminosity, a lower limit on $L_{\rm Q,bol}$; with the latest flare's energy the limit would be $\lesssim3$. $^{\rm x}$Recurrence intervals range over 18--25\,d \citep{Evans_2023,Guolo_2024}; the error is half that range. $E_{\rm fl}$ is the mean and scatter of six eruptions, computed as in note b from the published peak fluxes (0.3--2 or 0.3--0.8\,keV, converted with a 150\,eV blackbody) and widths \citep{Guolo_2024}. $^{\rm y}$$L_{\rm Q}$ is the disk-model bolometric luminosity of the quiescence detected by XMM-Newton in 2024, after the eruptions stopped \citep{Pasham_2024}; during the eruptions only $L_{\rm Q,bol}\leq9\times10^{41}$\,erg\,s$^{-1}$ is known \citep{Guolo_2024}.}
\end{deluxetable*}

\section{Comparison with Observations}
\label{sec:obs}
Table \ref{tab:qpe_summary} provides a summary of the systems considered in this Letter. We highlight a few aspects of several systems below and synthesize our interpretation of different sources in \S \ref{sec:disc}.   

\subsection{QPEs Following TDEs}
\label{sec:QPEafterTDE}

The QPEs in AT 2019qiz and AT 2022upj are the prototypical sources cementing the observational connection between QPEs and TDEs (alongside XMMSL1 and J2344 \citealt{Chakraborty_2021,Baldini_26}).   This connection was originally proposed in the context of stellar orbiter interpretations of QPEs \citep{Miniutti_2019,Linial_Metzger_23}.  We have shown, however, that the flares in AT 2019qiz and AT 2022upj are difficult to understand in the star-disk collision models (Fig. \ref{fig:Eflare}):  the observed flares are $\sim 100$ times more energetic than the maximum flare energy in star-disk collision models.   This factor of $\sim 100$ could in principle be reconciled by having a much thinner disk with $h \sim 10^{-3}$ (eq. \ref{eq:Emaxstar}) but this is inconsistent with the time-evolution of the TDEs in AT 2019qiz and AT 2022upj.    Alternatively, a massive star with its larger geometric cross section (eqs. \ref{eq:Emaxd}-\ref{eq:Emaxstarecc}) and/or an intermediate mass black hole with a low-inclination orbit relative to the disk (eq. \ref{eq:EmaxdBH}) could increase the energetics in the orbiter model. Both of these possibilities are very challenging, however, from a rate perspective.   

The simplest interpretation is likely that the QPEs in AT 2019qiz and AT 2022upj are produced by disk instabilities. 
Indeed, the large variation in the recurrence times in AT 2022upj \citep{Chakraborty_25} is more readily understood in the disk instability model.   Why, however, would QPEs then be associated with TDEs?   One possibility is that the instabilities are due to disk tearing:  TDEs are promising sources for disk tearing given the expected mis-alignment of the black hole spin and disk angular momentum.  Another possibility is that TDEs are unusual in having thermal X-ray spectra (i.e., no corona) perhaps suggestive of a comparatively weakly magnetized disk more prone to radiation instabilities.   On the other hand, the soft state of X-ray binaries show relatively thermal spectra but no sign of thermal or viscous instabilities.

One puzzle in the disk instability interpretation is that modeling of the time evolution of the TDE disks in AT 2019qiz and AT 2022upj suggests that when the QPE flares arise the outer radius of the disk is such that the orbital period is comparable to the observed recurrence time, i.e., $P_{\rm orb}(R_{\rm d,out}) \sim t_{\rm rec}$ \citep{Nicholl2024}. It is natural in an orbiter model for QPEs to first appear (and be brightest) at this time \citep{Linial2025}.   We do not have a simple explanation for why this rough equality might be satisfied in disk instability models.    A clear test of the disk instability interpretation is the recurrence time evolution predicted in \S \ref{sec:trecevol} and \ref{sec:accum}.   

\subsection{ASASSN-14ko}
\label{sec:14ko}

ASASSN-14ko is a periodically flaring active galactic nucleus (AGN) in the galaxy ESO 253-G003.   ASASSN-14ko's $\sim 25$ observed flares reveal a mean recurrence time of $P_0=115.6 \pm 2.2 \, \rm days$, with an observed period evolution of $\dot{P} = -0.0026 \pm 0.0006$ \citep{Payne_2021,Payne2023}.  ASASSN-14ko was originally interpreted as a repeating partial TDE, and indeed this interpretation remains attractive.   However, ASASSN-14ko shows many similar repeating flares, unlike several other repeating partial TDE candidates that show only a few flares: e.g., TDE 2022dbl (ASASSN-22ci) and TDE 2020vdq (ZTF20acaazkt) both disappeared after two flares \citep{Hinkle2026} while J04560 shows large changes in recurrence time and flare luminosity \citep{Liu_obs_24}. This could be because the outcomes of partial TDEs depend sensitively on stellar structure, potentially resulting in a diverse range of observed RNTs (e.g., \citealt{Bandopadhyay2025}).   However, the large period evolution in ASASSN-14ko is also difficult to reconcile in a partial TDE model \citep{Linial_Quataert_24a}.   It could instead be produced by secular evolution of the accretion rate changing the instabilty radius. Fig.~\ref{fig:E_fl_vs_E_Q} and \ref{fig:Eflare} show that the quiescent emission and flares of ASASSN-14ko are in fact energetically consistent with a disk instability origin.   The very different observational appearance of ASASSN-14ko relative to QPE sources could be because the longer period in ASASSN-14ko corresponds to a larger instability radius and super-Eddington accretion during the unstable disk phase (e.g., Eq.~\ref{eq:L_fl} predicts near-Eddington accretion for $t_{\rm rec} \approx 115 \, \rm d$ and $M_{\bullet} \gtrsim 10^7 \, \rm M_\odot$).   This could produce outflows and the reprocessing gas at larger radii needed to explain the observed bright optical flares.

\subsection{Other Repeating Partial TDE Candidates}
\label{sec:obspTDE}

Other RNTs that show multiple recurring flares include HLX-1 and J04560, often interpreted as repeating partial TDEs \citep[rpTDE,][]{Liu_obs_2023,Liu_obs_24,Yu2026}. A puzzling aspect of this interpretation is the evolution of their recurrence time. In J04560, $t_{\rm rec}$ decreased rapidly from an initial 300 d down to 230 d over the course of the first 3 observed flares, and then continued to gradually decrease to an interval of about 190 d between the 4th and 5th flares. In contrast, the recurrence time in HLX-1 evolved following the opposite pattern -- the initial interval was approximately 1 year, increasing gradually at first, followed by a rapid increase towards the last two observed flares, where the recurrence time almost doubled to more than 2 years, with no additional flares detected afterwards.

The recurrence time evolution observed in HLX-1 and J04560 could be driven by secular changes in the background disk in a disk instability model.  The observed changes in recurrence time  of order the recurrence time itself requires that the accretion rate change by order itself on a viscous time.   This is plausible though not trivial to realize.   Here we consider the energetic (and other) requirements in rpTDE models and then in the next section comment on lessons learned from these RNTs for shorter period QPE sources such as {\it Ansky.}

Consider a pericenter passage that removes mass $\Delta m_\star > 0$ from the orbiter, and results in a change to its orbital period, from $P$ to $P + \Delta P$. The corresponding change in orbital energy is
\begin{multline}
    \Delta E_{\rm orb} = \\
    -\frac{1}{2}(2\pi G \MBH)^{2/3} \left[
  (m_\star-\Delta m_\star){(P+\Delta P)^{-2/3}} - {m_\star P^{-2/3}} \right] \simeq \\
  |E_{\rm orb}| \left[ \frac{2}{3}\frac{\Delta P}{P} + \frac{\Delta m_\star}{m_\star} \right] \,.
\end{multline}
For J04560, \cite{Liu_obs_24} argue that the observed change $\Delta P=-70 \, \rm d$ is compatible with a partial TDE of a terminal-age solar mass star, losing 80-90\% of its mass during the passage that produced the 2nd flare, with much lower fractional mass loss in subsequent passages. In this interpretation, the change in orbital energy is as high as $\Delta E_{\rm orb} \lesssim +(3.5-4)\times 10^{50} \, {\rm erg} \, M_{\bullet,7} m_1$ for the range $0.8 < \Delta m_\star/m_\star < 0.9$. This is about $10^2$ times the binding energy of the star, $E_{\rm bind} \sim Gm_\star^2/R_\star \approx 4\times 10^{48} \, {\rm erg} \, m_1^{1.2}$, ruling out stellar rotation and/or tides stored in the star itself as the relevant energy sink \citep{Linial_Quataert_24a}. On the other hand, the energy spread of the stripped debris 
$|\Delta E_{\rm strip}| \approx (\MBH/m_\star)^{1/3} Gm_\star \Delta m_\star/R_\star \approx 8\times 10^{50} \, {\rm erg} \, M_{\bullet,7}^{1/3} m_1^{0.9} (\Delta m_\star/m_\star)$ can potentially account for the increase in $E_{\rm orb}$, assuming that a large fraction of the stripped debris becomes more tightly bound to the SMBH than the orbiter itself.   Indeed, the theoretical model of \citet{Coughlin2025} predicts that the energy transferred to the surviving core can be much larger than the stellar binding energy, as required to explain the period change in J04560.   Note that if we set $|\Delta E_{\rm orb}| = f |\Delta E_{\rm strip}|$ (with $f \lesssim 1$ and in many cases $f \ll 1$) we can derive a general relation between the change in period and the change in mass:
\begin{equation}
\frac{|\Delta m|}{m_\star} \simeq \frac{\rtidal}{3 a f} \left(\frac{M_\bullet}{m_\star}\right)^{1/3} \, \frac{|\Delta P|}{P}
\label{eq:dmdP}
\end{equation}
where we have assumed $\Delta m/m_\star \ll \Delta P/P$.  

In HLX-1, the period increase $\Delta P \approx +1 \, \rm yr$ corresponds to an increase in orbital energy $\Delta E_{\rm orb} \simeq +(1.5-4)\times 10^{48} \, {\rm erg} \, M_{\bullet,4} m_1$ for $0 \leq \Delta m_\star/m_\star<0.9$. This increase in orbital energy is comparable to the star's binding energy, $E_{\rm bind}$.   Per the discussion of J04560 this change in energy is plausible in a rpTDE and the sign (increasing orbital period) is common when there is significant mass stripped \citep{Manukian2013,Cufari2023}.   

Another puzzle about HLX-1 in the repeating partial TDE interpretation is that its observed ratio of X-ray to optical luminosity $\sim 10-100$ is on the high end relative to other well-observed TDEs (see, e.g., Fig. 19 of \citealt{Guolo2024} for the latter) and its optical-UV emission appears consistent with a thin disk \citep{Yu2026}.  The latter is not the case in TDEs near peak; this is interpreted as a large reprocessing envelope produced by super-Eddington fallback in TDEs (e.g., \citealt{Roth2016}).  The consistency of HLX-1's SED with a thin near-Eddington disk is thus more natural in a disk instability model than in a rpTDE.   Moreover, theory robustly predicts that the fallback rate is yet more super-Eddington at the lower BH mass of $\sim 3 \times 10^4 M_\odot$ inferred for HLX-1, unless the stripped mass per pericenter passage is extremely small (e.g., Eq. \ref{eq:tedd_fb}).  This super-Eddington fallback should naively produce even more reprocessing gas in lower mass BH TDEs, not less as inferred by the low optical luminosity and disk-like spectrum in HLX-1.   A small stripped mass per pericenter passage could resolve this tension \citep{Yu2026} but is inconsistent with the small number of flares observed and the large observed period change:  Eq.~\eqref{eq:dmdP} requires $\Delta m/m_\star \simeq 0.05/f$ to produce $\Delta P/P \sim 1$ for HLX-1 so the fallback should be highly super-Eddington.

\subsection{Ansky}
\label{sec:ansky}
The repeating soft X-ray flares in \textit{Ansky} have been identified following an optical brightening classified as a ``changing-look'' AGN \citep{Hernandez-Garcia_25}. Remarkably, over the course of 2 years, a persistent increase in recurrence time has been observed, with $\dot{t}_{\rm rec} = +1.7\times 10^{-2}$, increasing from $5 \, \rm d$ in 2025 to $12 \, \rm d$ 2026 \citep{Chakraborty_26}. Such evolution is particularly challenging to explain within orbiter models, including repeated partial TDEs or orbiter-disk collisions \citep{Linial_Quataert_24a,Chakraborty_26}.

Within the disk-instability picture, a period increase as that seen in \textit{Ansky} could have several sources.  First, it could be attributed to an unstable disk fed from a mass reservoir located at some radius $\gtrsim R_{\rm inst}$.  For example, assuming the radiation pressure instability model, if the feeding rate $\dot{M}_{\rm ext}$ increases with time (perhaps due to depletion of the reservoir), the recurrence time should increase following Eq.~\eqref{eq:trecevolrad} (the same qualitative conclusion holds for tearing, although in that case an increasing recurrence time would require a decreasing disk scale-height and thus likely a decreasing accretion rate per Eq.~\ref{eq:trecevoltear}).   Alternatively, in a TDE model (or any model with a small circularization radius $\sim 10-100 \, \Rg$), the increasing recurrence time could be due to catching the system early, in the regime where the accumulation of the unstable disk mass and a decreasing accretion rate produces an increasing recurrence time:  Eq.~\eqref{eq:taccum} is of order the recurrence time observed in {\it Ansky}.   This  predicts that the recurrence time should  begin to decrease in time after a few years (Eq.~\ref{eq:tcrit}) and that the QPEs should subsequently shut off once $\dot{M} \lesssim \, 0.04 \, \MdotEdd$.  

Given the flare recurrence time $t_{\rm rec} \sim 10 \, \rm d$, we infer $R_{\rm inst} \approx 30 \, \Rg \, \alpha_{0.1}^{2/3} h_{\rm c,0.1}^{4/3}$. The accretion rate on the hot branch is therefore $\dot{M}_{\rm fl} \approx 0.6 \, \MdotEdd \, h_{\rm hot,0.3}^2 h_{\rm c,0.1}^{1/3} \alpha_{0.1}^{2/3}$, broadly consistent with the peak luminosities of \textit{Ansky}'s flares, $L_{\rm pk}^{\rm bol} \approx 0.1-0.3 \, {L_{\rm Edd} \, M_{\bullet,6}^{-1}}$ \citep{Hernandez-Garcia_25}. Accretion rates approaching $\MdotEdd$ are also expected to drive powerful, mildly relativistic outflows. Indeed, the flares in \textit{Ansky} shows strong evidence of repeating outflows with velocities $v_{\rm w} \sim 0.1$-$0.2\,c$ \citep{Chakraborty_26b}, also compatible with the velocity scale at $R_{\rm inst}$, $\sqrt{G\MBH /R_{\rm inst}} \approx 0.2 \, c \, \alpha_{0.1}^{-1/3} h_{\rm c,0.1}^{-2/3}$. The detection of a delayed UV counterpart to its X-ray flares \citep{Guo_26}, further reinforces this picture. An optically thick, super-Eddington outflow pushes the photon-trapping and photosphere radii to $\gg \Rg$, so at least a fraction of the emerging radiation is cooler, and shifts into the UV.

What are the lessons of the large recurrence time variations in the rpTDE candidates HLX-1 and J04560 for the large recurrence time variations in {\em Ansky}?   First we stress that it is very unlikely that {\em Ansky} is in fact a rpTDE whose flares are powered by accretion.  Ansky's estimated BH mass of $10^6 M_\odot$ precludes disruption of a white dwarf.  The period of 10 days then requires that the eccentricity can be at most $\sim 0.9$ in order for the star to not be fully tidally disrupted.   With such a modest eccentricity it is very difficult to produce a short duty cycle flare by accretion: the viscous time at any radius is $\sim 10^3 \alpha_{0.1}^{-1} h_{\rm c,0.01}^{-2}$ times the local orbital period and thus the viscous time near pericenter would be longer than the star's orbital period for $e \lesssim 0.9$.   Could the $\dot t_{\rm rec}$ in {\em Ansky} be due to mass stripping in a rpTDE even if the flares are not powered by accretion?  This is also not possible.  Evaluating Eq.~\eqref{eq:dmdP} for \textit{Ansky} gives $\Delta m/m_\star \simeq 0.03/f$ \citep{Chakraborty_26} so the system could only survive for $\sim 30 f$ orbits, which is less than the number of flares during the several years it has been observed to date.   These considerations strengthen the case for {\em Ansky} being powered by disk instability.

\section{Summary and Discussion}\label{sec:disc}

Motivated by recent developments in RNT observations, we considered  the possibility that at least some sources are driven by limit cycles of accretion disk instabilities.  Given the uncertain disk physics, we have intentionally focused on generic predictions of disk instability models, with some specifics motivated by disk tearing and radiation pressure instabilities (\S \ref{sec:tearing} and \ref{sec:rad}, respectively).
The disk instability interpretation of RNTs can naturally account for a wide range of timing phenomenology, including, e.g., erratic recurrence times, and persistent decay/increase in $t_{\rm rec}$, as is observed in a number of QPEs and RNTs.  Indeed, such erratic and secular timing evolution is surprisingly common in QPEs and RNTs if the underlying clock is an orbiting EMRI \citep{Payne2023,Arcodia_22, Chakraborty_26}.    Disk instability interpretations are also motivated by the fact that star or black hole collisions with accretion disks -- a popular model for QPEs -- underpredict the energetics of the longest period QPEs by a factor of $\sim 10-10^3$ (Fig. \ref{fig:Eflare}).

We propose 3 related observational diagnostics to motivate orbiter or disk instability interpretations:  
\begin{enumerate}
    \item The ratio of the flare energy to the quiescent disk luminosity radiated between flares $E_{\rm fl}/(L_{\rm Q} t_{\rm rec})$ (Fig. \ref{fig:E_fl_vs_E_Q}):   disk instability models predict $E_{\rm fl}/(L_{\rm Q} t_{\rm rec}) \gtrsim 0.1-1$ with larger values generally occurring for longer recurrence times.  By contrast, disk instabilities are more fine tuned for systems with $E_{\rm fl}/(L_{\rm Q} t_{\rm rec}) \ll 1$ because the models then require that only a small fraction of the local disk mass near the instability radius participate in the instability producing the flare.
    \item The flare energy at a given recurrence time relative to the prediction of EMRI-disk collision models (Fig \ref{fig:Eflare}).  EMRI-disk collision models predict a decreasing maximum flare energy as a function of recurrence time (independent of eccentricity and for both star or compact object EMRIs; see Appendix \ref{sec:EMRIapp} and Fig. \ref{fig:Eflare}).   By contrast, observations of QPEs and RNTs show that the flare energy is a strongly increasing function of $t_{\rm rec}$ (as noted previously by \citealt{Mummery2026}). 
    \item The timing regularity of the RNT, with more erratic timing favoring disk instability models.
\end{enumerate}

The third of these criteria is of course the most subjective.  A useful point of comparison here is the recurrence time distribution of the dwarf nova SS Cygni (powered by the hydrogen ionization instability; \citealt{Hameury2020}), which has a more than century long light-curve with $t_{\rm rec} \simeq 50 \pm 15$ days \citep{Cannizzo1992}.  The BH soft X-ray transient with the best long-term lightcurve appears to be 4U 1630-47.  Figures 1 of \citet{Capitanio2015} and \citet{Parra2025} show that its recurrence time is typically between 600 and 730 days, though with some clear outliers.  There is no reason that other disk instabilities would have these same recurrence time variations, but these observations do highlight the significant timing variations seen in observed accreting limit cycles.   We also note that  the secular evolution in accretion rate leading to secular recurrence time changes that we have invoked here for some RNTs is less likely to occur in binary systems given quasi-steady mass transfer from the companion star.

Observed RNTs seem to broadly divide into two classes in the context of the above three criteria.  There are short recurrence time systems such as GSN 069 and eRO-QPE2 whose timing is comparatively regular, flare energies are consistent with EMRI-disk collision models, and for which $E_{\rm fl}/(L_{\rm Q} t_{\rm rec}) \ll 1$.   These conditions are suggestive of an EMRI model.  By contrast, longer recurrence time systems typically have more irregular timing (e.g., eRO-QPE1, AT 2022upj, {\it Ansky}), flare energies too large to explain in EMRI-disk collision models, and $E_{\rm fl} \sim L_{\rm Q} t_{\rm rec}$ as expected in disk instability models.   

This comparison of models to observations leads us to tentatively suggest that there may be two classes of QPEs, one produced by stellar EMRIs (e.g., GSN 069 and eRO-QPE2) and one produced by disk instability (e.g., eRO-QPE1, AT 2022upj, {\it Ansky}, AT 2019qiz).  It is, however, clear that our understanding of both of these theoretical models is far from complete.  This leaves open the possibility that even the sources with $E_{\rm fl} \ll L_{\rm Q} t_{\rm rec}$ and more regular timing are produced by disk instabilities. 

{In EMRI models, several possibilities should be explored more to explain the energetics and timing of the longer period QPE systems.   The first is higher mass ratio EMRIs (i.e., intermediate mass BHs) which can strongly perturb the disk in a way not captured in simple collision models, perhaps producing a burst of accretion \citep{Dodd2025}.
Secondly, {do alternative stellar models to those considered in \citet{Yao2025} produce significantly more stellar mass loss for a given star-disk collision energy?   If so, this would increase the available flare energy in star-disk collisions (larger $\zeta$ in equation \ref{eq:dM}).} {Recurring accretion-powered flares can also arise from the coupled evolution of an orbiter and the accretion disk it collides with, as explored in \cite{Linial_Metzger_24b}. This flavor of models combines elements of the orbiter and disk-instability pictures. Repeated collisions with the disk ablate the orbiting star, and the ablated material and collisional heating inject mass and energy into the disk. If this heating is relatively weak, the ablation-fed disk is thermally unstable, and evolves in a limit cycle producing repeated accretion-powered flares on timescales of weeks to years.}  Finally, if longer period QPEs are stars on highly eccentric orbits with some tidal stripping by the BH, the mass stripped at pericenter could be larger than that produced by star-disk collisions, alleviating the energetic challenges highlighted in Appendix \ref{sec:EMRIapp} and Fig.~\ref{fig:Eflare}.  Moreover, for orbital periods $\lesssim 60$ days, the tidal energy spread in a rpTDE is less than the orbital energy (e.g., Eq.~11 of \citealt{Linial_Quataert_24a}). Most of the tidally stripped debris thus follows the star in its orbit, returning to collide with the disk as in models of QPEs from star-disk collisions \citep{Yao2025,Linial2025}.   This could lead to a continuum between star-disk and rpTDE/QPE models at orbital periods less than a few months.} {Star-disk collisions can produce quasi-thermal, shock-powered flares only if the collision site is sufficiently optically deep (see further discussion in \citealt{Linial2025}). At minimal requirement for producing the flare temperatures typical of RNTs is that the shock is radiation-mediated rather than collsionless, i.e., $\tau \gtrsim c/v$. Consider a star on a circular orbit that impacts a viscously spreading TDE disk of initial mass $f_{\rm d} m_\star /2$ and size $2 \rtidal$, with the emission dominated by shock-heated disk material \citep{Linial_Metzger_23}. If the disk conserves angular momentum as it spreads, the condition $\kappa \Sigmad > c/v_{\rm k}$, is only met for orbital periods shorter than roughly $P_{\rm orb}^{\rm \tau=c/v} \approx 80 \, {\rm d} \, f_{\rm d}^{1/2} M_{\bullet,6}^{-1/6}$ for a solar-type star. This optical-depth constraint does not have an analogous limit in disk-instability models, where the emission is powered by accretion on much smaller scales. {Disk-instability models  may thus produce QPE-like transients at longer recurrence times than orbiter models.}}

Perhaps the most promising path forward to better constraining QPE models is continued QPE timing observations.  EMRI models of eRO-QPE2 show that much of the current data from \citet{Arcodia_26} can be explained by interaction with a warped disk, and future observations can decisively test this interpretation \citep{Chakraborty2026}.   In addition, the disk instability models considered here predict that the recurrence time depends on the properties of the quiescent (non-flaring) disk and should evolve secularly in response to changes in the quiescent disk properties.  Detailed constraints on the quiescent disk emission as a function of time are thus particularly valuable (e.g., \citealt{Miniutti_23a,Guolo_25}). {For example, the relatively constant recurrence time in GSN 069 over a factor of 2 in quiescent bolometric luminosity \citep{Miniutti_23} is naively challenging to understand in a disk instability model.}  Disk instability models also predict strong secular recurrence time evolution for QPEs following a TDE given the significant change in accretion rate in the years following a TDE.  It is possible that in some cases the recurrence time will first increase in time (the accumulation limited phase; \S \ref{sec:accum}) before starting to decrease in time after a few years (Eq.~\ref{eq:tcrit}).

Repeating partial TDEs are often invoked to explain the longest duration RNTs, e.g., ASASSN-14ko, eRASSt J045650.3‒203750, AT 2023uqm and the off-nuclear repeating transient HLX-1.  Although a rpTDE interpreation of ASASSN-14ko is indeed attractive, we argue that there are some indications that it may instead be  produced by disk instability.  Its flare energetics and $E_{\rm fl}/(L_{\rm Q} t_{\rm rec})$ are consistent with this interpretation (Fig.~\ref{fig:E_fl_vs_E_Q} \& \ref{fig:Eflare}).   In addition, the  observed secularly decreasing period in ASASSN-14ko \citep{Payne2023} is difficult to understand in stellar orbiter models \citep{Linial_Quataert_24a} but can be qualitatively understood as a secularly evolving disk instability radius (\S \ref{sec:14ko}).  {rpTDE interpretations  are plausible for HLX-1 and J04560, though there are some challenges in understanding HLX-1 in particular in this interpretation (see \S \ref{sec:obspTDE}).}

Determining whether disk instabilities are indeed viable explanations for RNTs will require significant progress in understanding the radiation-magnetohydrodynamics of warped disks and near-Eddington accretion.  This is a challenging computational problem at the forefront of GRMHD simulations of disk accretion.  {Global GRMHD models of disk tearing in warped disks are still in their infancy \citep{Kaaz2023} and so it is unclear whether they can indeed produce quasi-stable recurrent outbursts.   Local simulations of radiation pressure dominated disks find that they can be thermally unstable \citep{Jiang2013}, as we have assumed here.   However, in global simulations radiation dominated disks appear stabilized by strong magnetic fields \citep{Sadowski2016,Huang2023,Zhang2026}, as conjectured by \citet{Begelman2007}.   The phenomenological model utilized here motivated by observations is a hybrid of these, with stable magnetically supported disks at lower accretion rates and unstable radiation supported disks at higher accretion rates.  QPE observations require a transition between radiation pressure and magnetic pressure support at a scale height $H/R \simeq 0.1$ (Eq.~\ref{eq:Efl}) or equivalently, at an accretion rate $\dot M/\dot M_{\rm Edd} \sim 0.04$, if radiation pressure unstable limit cycles are to account for QPE energetics.   Given the subtle physics of magnetic dynamos in disks, particularly in the low initial field and warped regime relevant to TDEs, significantly more work is needed to understand if there is indeed a regime of accretion via a limit cycle due to radiation unstable disks.  The remarkable variability of the galactic X-ray binary GRS 1915+105 \citep{Belloni2000} is good motivation for taking  seriously the possibility that real disks can do things not well-described by our current theoretical models.}

There are several puzzles raised by the phenomenological interpretations considered here that future work should address.  For example, interpreting the recurrence time of observed instabilities as a viscous time at the instability radius suggests that the instabilities originate surprisingly close to the last stable circular orbit (Fig.~\ref{fig:trec}). {A second puzzle concerns the QPE flare spectral evolution, whose rise is harder than their decay \citep{Arcodia_22}. This hysteresis is not captured in a simple model in which flares are powered by a modulated accretion rate that emits from a fixed area and with a constant color correction, which predicts $L\propto T^4$. This behavior, together with outflows seen during some flares \citep{Chakraborty_26b}, is not well understood in current disk instability models \citep{Pan_23,Sniegowska_23,Kaur2023}.} {We suggest that in some cases near-Eddington accretion during the flaring state could power outflows and thus also modify the temperature of the emitted radiation (\S \ref{sec:ansky}).} 

In the accretion instability models considered here, following a flare, the quiescent emission is naively expected to gradually evolve over a time $t_{\rm rec}$, as mass locally accumulates around $R_{\rm inst}$, or as the disk nodally precesses in the case of a warped, misaligned disk. Such variation in the quiescent emission is observed in the heartbeat state of GRS 1915 \citep{Neilsen2011}.  Observationally, however, the quiescent emission in most QPE sources appears to be constant between flares \citep[e.g.,][]{Arcodia2024}. It is unclear whether the lack of apparent quiescence modulation suffices to rule out the disk instability interpretation in these sources, or whether the simple models used here are insufficient for capturing the relevant disk physics. For example, GRMHD accretion simulations find non-trivial vertical stratification in accretion disks, so it is possible that disk material both accumulates (e.g., in the midplane) and accretes (e.g., in the surface layers) during quiescence and that the latter dominates the quiescent emission.   

\begin{acknowledgments}
We thank Eric Coughlin and Nick Kaaz for useful conversations, and Riccardo Arcodia, Wenbin Lu, and Brian Metzger for comments on the paper.   Support for this work was provided by NASA through the NASA Hubble Fellowship grant \#HST-HF2-51581.001-A awarded by the Space Telescope Science Institute, which is operated by the Association of Universities for Research in Astronomy, Inc., for NASA, under contract NAS5-26555. This research benefited from interactions at workshops funded by the Gordon and Betty Moore Foundation through grant GBMF 5076.01.
\end{acknowledgments}

\appendix

\section{QPE energetics in EMRI  models}

\label{sec:EMRIapp}

\citet{Linial2025} (see also \citealt{Mummery2026}) quantify the energetics of flares from stars colliding with accretion disks considering several different regimes:  flares dominated by direct star-disk collisions (e.g., \citealt{Linial_Metzger_23,Franchini_23}) and flares dominated by stellar debris liberated in a  previous star-disk collision returning to collide with the disk \citep{Yao2025,Yao2026_streams}.   
Here we expand on \citet{Linial2025} by providing  explicit functional forms for this upper limit on the flare energy as a function of disk and EMRI properties.  

Assume that a stellar EMRI of mass $m_\star$ and radius $R_\star$ is on a roughly circular orbit with semi-major axis $a$ and orbital period $P$.  Define the surface density of the background disk at the location of the orbiting star as $\Sigmad = M_{\rm d}/\pi a^2$ where $M_{\rm d}$ is the total disk mass interior to radius $r = a$ (there may be more mass at larger radii);  we are assuming that most of the mass is at large radii which is generally a good assumption. The disk scale-height at radius $r = a$ is $H = h a = 0.1 h_{0.1} a$ where $h$ is the dimensionless scale-height.   The disk midplane density is then $\rhod \approx \Sigmad/2 h a$.

The upper limit to the flare energy produced by the star shocking the disk with which it collides is given by the kinetic energy imparted to the shocked disk:   $E_{\rm max,d} \simeq \pi R_\star^2 \Sigmad v_{\rm k}^2$, where $v_{\rm k}$ is the star's orbital velocity.  This yields
\begin{equation}
E_{\rm max,d} \simeq 10^{46} \, {\rm erg} \, \left(\frac{P}{{\rm day}}\right)^{-2} \left(\frac{M_{\rm d}}{0.25 M_\odot} \right)  \left(\frac{R_\star}{R_\odot}\right)^2
\label{eq:Emaxd}
\end{equation}
In Eq.\eqref{eq:Emaxd} we have normalized the disk mass at the EMRI location to a typical stellar mass motivated the association of QPEs with TDEs.   One can, of course, take a larger disk mass in equation \ref{eq:Emaxd} instead.  

In addition to the star shocking the disk, the star-disk collision also unbinds a significant amount of mass from the star.  This stellar debris then returns half an orbit later to collide again with the disk, potentially powering a luminous flare     Assuming $1 \lesssim H/R_\star \lesssim 100$ the mass-loss per star collision with the disk is given by Eq.~5 of \citet{Yao2025}
\begin{equation} \label{eq:dM}
    \frac{\Delta m_\star}{m_\star} \simeq 0.03 \, \zeta_{0.03} \frac{p_{\rm ram}}{p_\star}
\end{equation}
where $p_{\rm ram} = \rhod v_{\rm k}^2 / 2$, $p_\star = G m_\star^2/4 \pi R_\star^4$.   In Eq.~\eqref{eq:dM}, $\zeta = 0.03 \zeta_{0.03}$ is the dimensionless efficiency of stellar mass loss in the star-disk collision calibrated from \citet{Yao2025}'s simulations.   

The maximum available energy in the QPE flare is the kinetic energy of the stellar debris when it returns and collides with the disk:\footnote{\citet{Mummery2026} estimates an upper limit on the flare energy using the disk mass impacted by the stellar debris and assuming this mass is accelerated to velocity $v_{\rm k}$.  This is an over estimate of the available energy because the stellar debris density is less than disk density:  only the lower density component is accelerated to $\sim v_{\rm k}$ in the collision.}:   
$E_{\rm max,\star} \simeq \Delta m_\star v_{\rm k}^2 / 2$.  This is because at large orbital periods the disk density exceeds the stellar debris density so it is the latter that is shocked to high speeds $\sim v_{\rm k}$.   Collecting expressions we find
\begin{equation}
E_{max,\star} \simeq  10^{46} \, {\rm erg} \, \frac{\zeta_{0.03}}{h_{0.1}} \, \left(\frac{P}{{\rm day}}\right)^{-10/3} \left(\frac{M_{\rm d}}{0.25 M_\odot} \right) \left(\frac{M_\bullet}{10^6 M_\odot}\right)^{1/3} \left(\frac{R_\star}{R_\odot}\right)^4
\label{eq:Emaxstar}
\end{equation}
For fiducial parameters, the shocked stellar debris energy in Eq.~\eqref{eq:Emaxstar} is comparable to the shocked disk energy in Eq.~\ref{eq:Emaxd} around $P \sim$ a day.   The energy estimates in Eqs.~\ref{eq:Emaxd} and \ref{eq:Emaxstar} are consistent with the numerical simulations of star-disk collisions in \citet{Yao2026_streams} (note that they took a thinner and more massive disk with $h \sim 0.01$ and $M_{\rm d} \sim 1.5 M_\odot$).

Eqs.~\eqref{eq:Emaxd} \&  \ref{eq:Emaxstar} can be generalized to a finite eccentricity.  Eccentricity changes the orbital velocity at the star-disk collision, the disk density at the collision point, and the debris kinetic energy when it returns to collide with the disk.   The available energy in general depends on the location of collision points and on the density profile of the disk.   Assuming a constant $h/r$ which implies $\rhod \propto r^{-3/2}$ and maximizing the energy over the orbital phase of the collision point in the high eccentricity limit, we find 
\begin{equation}
E_{\rm max,d}(\rp,P)
\simeq
4 \times10^{46}\ {\rm erg}\,
\left(\frac{M_{\rm d}(a)}{0.25M_\odot}\right)
\left(\frac{P}{\rm day}\right)^{-1}
\left(\frac{m_\star}{M_\odot}\right)^{1/2}
\left(\frac{R_\star}{R_\odot}\right)^{1/2}
\left(\frac{\rp}{3r_t}\right)^{-3/2}
\label{eq:Emaxdiskecc}
\end{equation}
and
\begin{equation}
\begin{split}
E_{\max,\star}(\rp,P)
\simeq{}&
5.6\times10^{46}\ {\rm erg}\,
\frac{\zeta_{0.03}}{h_{0.1}}
\left(\frac{M_{\rm d}(a)}{0.25 M_\odot}\right)
\left(\frac{P}{\rm day}\right)^{-1}
\\
&\times
\left(\frac{M_\bullet}{10^6M_\odot}\right)^{1/3}
\left(\frac{m_\star}{M_\odot}\right)^{1/6}
\left(\frac{R_\star}{R_\odot}\right)^{1/2}
\left(\frac{\rp}{3r_t}\right)^{-7/2}.
\label{eq:Emaxstarecc}
\end{split}
\end{equation}
Here we have expressed the stellar orbit in terms of its period and pericenter distance scaled to the tidal radius.
Stars with $\rp \lesssim 3-4 r_t$ cannot survive for long in the face of tidal heating \citep{Yao2026}.  Eqs.~\eqref{eq:Emaxdiskecc} \& \ref{eq:Emaxstarecc} have a much weaker scaling with orbital period than its circular period counterpart for a fixed $\rp/r_t$.  However, they still predict maximum flare energies below the data in Fig.~\ref{fig:Eflare} at  orbital periods of days-weeks, unless $\zeta_{0.03}/h_{0.1} \gg 1$.  Eqs.~\eqref{eq:Emaxdiskecc} \& \ref{eq:Emaxstarecc} correspond to $90^\circ$ inclination and an eccentricity vector normal to the disk plane. Along the apsidal precession cycle, the collision energy is reduced, approaching a minimum when the eccentricity vector is aligned with the disk plane. This effect would produce a temporal evolution of the flare energy, likely inconsistent with current QPE observations.

For completeness, we also provide the analogous expression for the flare energy produced by a stellar mass BH of mass $M_{\bullet,c}$ colliding with a disk on circular co-rotating orbit of inclination $i$ (low inclinations decrease the relative velocity, increasing the Bondi radius and thus the available energy; \citealt{Tagawa_23}):
\begin{equation}
E_{\rm max,BH} \simeq 10^{43} \, {\rm erg} \, \left(\frac{P}{{\rm day}}\right)^{-2/3} \left(\frac{M_{\rm d}}{0.25 M_\odot} \right) \left(\frac{M_{\bullet,c}}{100 \, M_\odot}\right)^2 \left(\frac{M_{\bullet}}{10^6 \, M_\odot}\right)^{-4/3} 
\sin^{-2}(i)
\label{eq:EmaxdBH}
\end{equation}
For reasonable $\sin(i)$ and $M_{\bullet,c}$, this is negligible compared to the observed energy in QPE flares at orbital periods of days (Fig. \ref{fig:Eflare}).    The only viable part of parameter space requires an IMBH with $M_{\bullet,c} \sim 10^{3-4} M_\odot$ and $\sin(i) \ll 1$ which is challenging on rate grounds given the short gravitational wave lifetimes. 

\bibliography{main}{}

@ARTICLE{Linial_Quataert_24a,
       author = {{Linial}, Itai and {Quataert}, Eliot},
        title = "{Period evolution of repeating transients in galactic nuclei}",
      journal = {\mnras},
         year = 2024,
        month = jan,
       volume = {527},
       number = {2},
        pages = {4317-4329},
          doi = {10.1093/mnras/stad3470},
archivePrefix = {arXiv},
       eprint = {2309.15849},
 primaryClass = {astro-ph.HE},
       adsurl = {https://ui.adsabs.harvard.edu/abs/2024MNRAS.527.4317L}
}

@ARTICLE{Chakraborty_26,
       author = {{Chakraborty}, Joheen and {Rappaport}, Saul A. and {Arcodia}, Riccardo and {Linial}, Itai and {Miniutti}, Giovanni and {Burdge}, Kevin B. and {Cuadra}, Jorge and {Giustini}, Margherita and {Hern{\'a}ndez-Garc{\'\i}a}, Lorena and {Kara}, Erin and {Ricci}, Claudio and {S{\'a}nchez-S{\'a}ez}, Paula and {Yao}, Philippe},
        title = "{A Positive Period Derivative in the Quasiperiodic Eruptions of ZTF19acnskyy}",
      journal = {\apjl},
         year = 2026,
        month = apr,
       volume = {1001},
       number = {1},
          eid = {L6},
        pages = {L6},
          doi = {10.3847/2041-8213/ae548b},
archivePrefix = {arXiv},
       eprint = {2602.16776},
 primaryClass = {astro-ph.HE},
       adsurl = {https://ui.adsabs.harvard.edu/abs/2026ApJ..1001L...6C}
}

@ARTICLE{Liu_25,
       author = {{Liu}, Chang and {Yarza}, Ricardo and {Ramirez-Ruiz}, Enrico},
        title = "{Repeating Partial Tidal Encounters of Sun-like Stars Leading to Their Complete Disruption}",
      journal = {\apj},
         year = 2025,
        month = jan,
       volume = {979},
       number = {1},
          eid = {40},
        pages = {40},
          doi = {10.3847/1538-4357/ad9b0b},
archivePrefix = {arXiv},
       eprint = {2406.01670},
 primaryClass = {astro-ph.HE},
       adsurl = {https://ui.adsabs.harvard.edu/abs/2025ApJ...979...40L}
}

@ARTICLE{Liu_23,
       author = {{Liu}, Chang and {Mockler}, Brenna and {Ramirez-Ruiz}, Enrico and {Yarza}, Ricardo and {Law-Smith}, Jamie A.~P. and {Naoz}, Smadar and {Melchor}, Denyz and {Rose}, Sanaea},
        title = "{Tidal Disruption Events from Eccentric Orbits and Lessons Learned from the Noteworthy ASASSN-14ko}",
      journal = {\apj},
         year = 2023,
        month = feb,
       volume = {944},
       number = {2},
          eid = {184},
        pages = {184},
          doi = {10.3847/1538-4357/acafe1},
archivePrefix = {arXiv},
       eprint = {2206.13494},
 primaryClass = {astro-ph.HE},
       adsurl = {https://ui.adsabs.harvard.edu/abs/2023ApJ...944..184L}
}

@ARTICLE{Tagawa_23,
       author = {{Tagawa}, Hiromichi and {Haiman}, Zolt{\'a}n},
        title = "{Flares from stars crossing active galactic nucleus discs on low-inclination orbits}",
      journal = {\mnras},
         year = 2023,
        month = nov,
       volume = {526},
       number = {1},
        pages = {69-79},
          doi = {10.1093/mnras/stad2616},
archivePrefix = {arXiv},
       eprint = {2304.03670},
 primaryClass = {astro-ph.HE},
       adsurl = {https://ui.adsabs.harvard.edu/abs/2023MNRAS.526...69T}
}

@ARTICLE{Bykov_25,
       author = {{Bykov}, S.~D. and {Gilfanov}, M.~R. and {Sunyaev}, R.~A. and {Medvedev}, P.~S.},
        title = "{Further evidence of quasi-periodic eruptions in a tidal disruption event AT2019vcb by SRG/eROSITA}",
      journal = {\mnras},
         year = 2025,
        month = jun,
       volume = {540},
       number = {1},
        pages = {30-36},
          doi = {10.1093/mnras/staf686},
archivePrefix = {arXiv},
       eprint = {2409.16908},
 primaryClass = {astro-ph.HE},
       adsurl = {https://ui.adsabs.harvard.edu/abs/2025MNRAS.540...30B}
}

@ARTICLE{Arcodia_22,
       author = {{Arcodia}, R. and {Miniutti}, G. and {Ponti}, G. and {Buchner}, J. and {Giustini}, M. and {Merloni}, A. and {Nandra}, K. and {Vincentelli}, F. and {Kara}, E. and {Salvato}, M. and {Pasham}, D.},
        title = "{The complex time and energy evolution of quasi-periodic eruptions in eRO-QPE1}",
      journal = {\aap},
         year = 2022,
        month = jun,
       volume = {662},
          eid = {A49},
        pages = {A49},
          doi = {10.1051/0004-6361/202243259},
archivePrefix = {arXiv},
       eprint = {2203.11939},
 primaryClass = {astro-ph.HE},
       adsurl = {https://ui.adsabs.harvard.edu/abs/2022A&A...662A..49A}
}

@ARTICLE{Pan_22,
       author = {{Pan}, Xin and {Li}, Shuang-Liang and {Cao}, Xinwu and {Miniutti}, Giovanni and {Gu}, Minfeng},
        title = "{A Disk Instability Model for the Quasi-periodic Eruptions of GSN 069}",
      journal = {\apjl},
         year = 2022,
        month = apr,
       volume = {928},
       number = {2},
          eid = {L18},
        pages = {L18},
          doi = {10.3847/2041-8213/ac5faf},
archivePrefix = {arXiv},
       eprint = {2203.12137},
 primaryClass = {astro-ph.GA},
       adsurl = {https://ui.adsabs.harvard.edu/abs/2022ApJ...928L..18P}
}

@ARTICLE{Pan_23,
       author = {{Pan}, Xin and {Li}, Shuang-Liang and {Cao}, Xinwu},
        title = "{Application of the Disk Instability Model to All Quasiperiodic Eruptions}",
      journal = {\apj},
         year = 2023,
        month = jul,
       volume = {952},
       number = {1},
          eid = {32},
        pages = {32},
          doi = {10.3847/1538-4357/acd180},
archivePrefix = {arXiv},
       eprint = {2305.02071},
 primaryClass = {astro-ph.HE},
       adsurl = {https://ui.adsabs.harvard.edu/abs/2023ApJ...952...32P}
}

@ARTICLE{Sniegowska_23,
       author = {{{\'S}niegowska}, Marzena and {Grz{\c{e}}dzielski}, Miko{\l}aj and {Czerny}, Bo{\.z}ena and {Janiuk}, Agnieszka},
        title = "{Modified models of radiation pressure instability applied to 10, {}10$^{5}$, and {}10$^{7}$ M$_{☉}$ accreting black holes}",
      journal = {\aap},
         year = 2023,
        month = apr,
       volume = {672},
          eid = {A19},
        pages = {A19},
          doi = {10.1051/0004-6361/202243828},
archivePrefix = {arXiv},
       eprint = {2204.10067},
 primaryClass = {astro-ph.HE},
       adsurl = {https://ui.adsabs.harvard.edu/abs/2023A&A...672A..19S}
}

@ARTICLE{Hernandez-Garcia_25,
       author = {{Hern{\'a}ndez-Garc{\'\i}a}, Lorena and {Chakraborty}, Joheen and {S{\'a}nchez-S{\'a}ez}, Paula and {Ricci}, Claudio and {Cuadra}, Jorge and {McKernan}, Barry and {Ford}, K.~E. Saavik and {Ar{\'e}valo}, Patricia and {Rau}, Arne and {Arcodia}, Riccardo and {Kara}, Erin and {Liu}, Zhu and {Merloni}, Andrea and {Bruni}, Gabriele and {Goodwin}, Adelle and {Arzoumanian}, Zaven and {Assef}, Roberto J. and {Baldini}, Pietro and {Bayo}, Amelia and {Bauer}, Franz E. and {Bernal}, Santiago and {Brightman}, Murray and {Calistro Rivera}, Gabriela and {Gendreau}, Keith and {Homan}, David and {Krumpe}, Mirko and {Lira}, Paulina and {Mart{\'\i}nez-Aldama}, Mary Loli and {Salvato}, Mara and {Sotomayor}, Bel{\'e}n},
        title = "{Discovery of extreme quasi-periodic eruptions in a newly accreting massive black hole}",
      journal = {Nature Astronomy},
         year = 2025,
        month = jun,
       volume = {9},
        pages = {895-906},
          doi = {10.1038/s41550-025-02523-9},
archivePrefix = {arXiv},
       eprint = {2504.07169},
 primaryClass = {astro-ph.HE},
       adsurl = {https://ui.adsabs.harvard.edu/abs/2025NatAs...9..895H}
}

@ARTICLE{Payne2023,
       author = {{Payne}, Anna V. and {Auchettl}, Katie and {Shappee}, Benjamin J. and {Kochanek}, Christopher S. and {Boyd}, Patricia T. and {Holoien}, Thomas W.-S. and {Fausnaugh}, Michael M. and {Ashall}, Chris and {Hinkle}, Jason T. and {Vallely}, Patrick J. and {Stanek}, K.~Z. and {Thompson}, Todd A.},
        title = "{Chandra, HST/STIS, NICER, Swift, and TESS Detail the Flare Evolution of the Repeating Nuclear Transient ASASSN -14ko}",
      journal = {\apj},
         year = 2023,
        month = jul,
       volume = {951},
       number = {2},
          eid = {134},
        pages = {134},
          doi = {10.3847/1538-4357/acd455},
archivePrefix = {arXiv},
       eprint = {2206.11278},
 primaryClass = {astro-ph.HE},
       adsurl = {https://ui.adsabs.harvard.edu/abs/2023ApJ...951..134P}
}

@ARTICLE{Yao2023,
       author = {{Yao}, Yuhan and {Ravi}, Vikram and {Gezari}, Suvi and {van Velzen}, Sjoert and {Lu}, Wenbin and {Schulze}, Steve and {Somalwar}, Jean J. and {Kulkarni}, S.~R. and {Hammerstein}, Erica and {Nicholl}, Matt and {Graham}, Matthew J. and {Perley}, Daniel A. and {Cenko}, S. Bradley and {Stein}, Robert and {Ricarte}, Angelo and {Chadayammuri}, Urmila and {Quataert}, Eliot and {Bellm}, Eric C. and {Bloom}, Joshua S. and {Dekany}, Richard and {Drake}, Andrew J. and {Groom}, Steven L. and {Mahabal}, Ashish A. and {Prince}, Thomas A. and {Riddle}, Reed and {Rusholme}, Ben and {Sharma}, Yashvi and {Sollerman}, Jesper and {Yan}, Lin},
        title = "{Tidal Disruption Event Demographics with the Zwicky Transient Facility: Volumetric Rates, Luminosity Function, and Implications for the Local Black Hole Mass Function}",
      journal = {\apjl},
         year = 2023,
        month = sep,
       volume = {955},
       number = {1},
          eid = {L6},
        pages = {L6},
          doi = {10.3847/2041-8213/acf216},
archivePrefix = {arXiv},
       eprint = {2303.06523},
 primaryClass = {astro-ph.HE},
       adsurl = {https://ui.adsabs.harvard.edu/abs/2023ApJ...955L...6Y}
}

@ARTICLE{Liu2024,
       author = {{Liu}, Zhu and {Ryu}, Taeho and {Goodwin}, A.~J. and {Rau}, A. and {Homan}, D. and {Krumpe}, M. and {Merloni}, A. and {Grotova}, I. and {Anderson}, G.~E. and {Malyali}, A. and {Miller-Jones}, J.~C.~A.},
        title = "{Rapid evolution of the recurrence time in the repeating partial tidal disruption event eRASSt J045650.3‒203750}",
      journal = {\aap},
         year = 2024,
        month = mar,
       volume = {683},
          eid = {L13},
        pages = {L13},
          doi = {10.1051/0004-6361/202348682},
archivePrefix = {arXiv},
       eprint = {2401.14091},
 primaryClass = {astro-ph.HE},
       adsurl = {https://ui.adsabs.harvard.edu/abs/2024A&A...683L..13L}
}

@ARTICLE{Arcodia_24,
       author = {{Arcodia}, R. and {Liu}, Z. and {Merloni}, A. and {Malyali}, A. and {Rau}, A. and {Chakraborty}, J. and {Goodwin}, A. and {Buckley}, D. and {Brink}, J. and {Gromadzki}, M. and {Arzoumanian}, Z. and {Buchner}, J. and {Kara}, E. and {Nandra}, K. and {Ponti}, G. and {Salvato}, M. and {Anderson}, G. and {Baldini}, P. and {Grotova}, I. and {Krumpe}, M. and {Maitra}, C. and {Miller-Jones}, J.~C.~A. and {Ramos-Ceja}, M.~E.},
        title = "{The more the merrier: SRG/eROSITA discovers two further galaxies showing X-ray quasi-periodic eruptions}",
      journal = {\aap},
         year = 2024,
        month = apr,
       volume = {684},
          eid = {A64},
        pages = {A64},
          doi = {10.1051/0004-6361/202348881},
archivePrefix = {arXiv},
       eprint = {2401.17275},
 primaryClass = {astro-ph.HE},
       adsurl = {https://ui.adsabs.harvard.edu/abs/2024A&A...684A..64A}
}

@ARTICLE{Gultekin_09,
       author = {{G{\"u}ltekin}, Kayhan and {Richstone}, Douglas O. and {Gebhardt}, Karl and {Lauer}, Tod R. and {Tremaine}, Scott and {Aller}, M.~C. and {Bender}, Ralf and {Dressler}, Alan and {Faber}, S.~M. and {Filippenko}, Alexei V. and {Green}, Richard and {Ho}, Luis C. and {Kormendy}, John and {Magorrian}, John and {Pinkney}, Jason and {Siopis}, Christos},
        title = "{The M-{\ensuremath{\sigma}} and M-L Relations in Galactic Bulges, and Determinations of Their Intrinsic Scatter}",
      journal = {\apj},
         year = 2009,
        month = jun,
       volume = {698},
       number = {1},
        pages = {198-221},
          doi = {10.1088/0004-637X/698/1/198},
archivePrefix = {arXiv},
       eprint = {0903.4897},
 primaryClass = {astro-ph.GA},
       adsurl = {https://ui.adsabs.harvard.edu/abs/2009ApJ...698..198G}
}

@ARTICLE{Yu2026,
       author = {{Yu}, Fangyuan and {Mummery}, Andrew and {Guolo}, Muryel},
        title = "{HLX-1 as a Repeating Partial Tidal Disruption Event around an Intermediate-Mass Black Hole}",
      journal = {arXiv e-prints},
         year = 2026,
        month = sep,
          eid = {arXiv:2609.38694},
        pages = {arXiv:2609.38694},
          doi = {10.48550/arXiv.2609.38694},
archivePrefix = {arXiv},
       eprint = {2609.38694},
 primaryClass = {astro-ph.HE},
       adsurl = {https://ui.adsabs.harvard.edu/abs/2026arXiv260938694Y}
}

@ARTICLE{Zhang2026,
       author = {{Zhang}, Lizhong and {Stone}, James M. and {Davis}, Shane W. and {Jiang}, Yan-Fei and {Mullen}, Patrick D. and {White}, Christopher J.},
        title = "{Radiation GRMHD Models of Accretion onto Stellar-mass Black Holes. III. Near-Eddington Accretion}",
      journal = {\apj},
         year = 2026,
        month = sep,
       volume = {1009},
       number = {1},
          eid = {49},
        pages = {49},
          doi = {10.3847/1538-4357/ae9d58},
archivePrefix = {arXiv},
       eprint = {2603.05588},
 primaryClass = {astro-ph.HE},
       adsurl = {https://ui.adsabs.harvard.edu/abs/2026ApJ..1009...49Z}
}

@ARTICLE{McClintock2004,
       author = {{McClintock}, Jeffrey E. and {Narayan}, Ramesh and {Rybicki}, George B.},
        title = "{On the Lack of Thermal Emission from the Quiescent Black Hole XTE J1118+480: Evidence for the Event Horizon}",
      journal = {\apj},
         year = 2004,
        month = nov,
       volume = {615},
       number = {1},
        pages = {402-415},
          doi = {10.1086/424474},
archivePrefix = {arXiv},
       eprint = {astro-ph/0403251},
 primaryClass = {astro-ph},
       adsurl = {https://ui.adsabs.harvard.edu/abs/2004ApJ...615..402M}
}

@ARTICLE{Chen1997,
       author = {{Chen}, Wan and {Shrader}, C.~R. and {Livio}, Mario},
        title = "{The Properties of X-Ray and Optical Light Curves of X-Ray Novae}",
      journal = {\apj},
         year = 1997,
        month = dec,
       volume = {491},
       number = {1},
        pages = {312-338},
          doi = {10.1086/304921},
archivePrefix = {arXiv},
       eprint = {astro-ph/9707138},
 primaryClass = {astro-ph},
       adsurl = {https://ui.adsabs.harvard.edu/abs/1997ApJ...491..312C}
}

@ARTICLE{Froning2011,
       author = {{Froning}, Cynthia S. and {Cantrell}, Andrew G. and {Maccarone}, Thomas J. and {France}, Kevin and {Khargharia}, Juthika and {Winter}, Lisa M. and {Robinson}, Edward L. and {Hynes}, Robert I. and {Broderick}, Jess W. and {Markoff}, Sera and {Torres}, Manuel A.~P. and {Garcia}, Michael and {Bailyn}, Charles D. and {Prochaska}, J. Xavier and {Werk}, Jessica and {Thom}, Chris and {B{\'e}land}, St{\'e}phane and {Danforth}, Charles W. and {Keeney}, Brian and {Green}, James C.},
        title = "{Multiwavelength Observations of A0620-00 in Quiescence}",
      journal = {\apj},
         year = 2011,
        month = dec,
       volume = {743},
       number = {1},
          eid = {26},
        pages = {26},
          doi = {10.1088/0004-637X/743/1/26},
archivePrefix = {arXiv},
       eprint = {1109.1813},
 primaryClass = {astro-ph.SR},
       adsurl = {https://ui.adsabs.harvard.edu/abs/2011ApJ...743...26F}
}

@ARTICLE{McClintock2003,
       author = {{McClintock}, Jeffrey E. and {Narayan}, Ramesh and {Garcia}, Michael R. and {Orosz}, Jerome A. and {Remillard}, Ronald A. and {Murray}, Stephen S.},
        title = "{Multiwavelength Spectrum of the Black Hole XTE J1118+480 in Quiescence}",
      journal = {\apj},
         year = 2003,
        month = aug,
       volume = {593},
       number = {1},
        pages = {435-451},
          doi = {10.1086/376406},
archivePrefix = {arXiv},
       eprint = {astro-ph/0304535},
 primaryClass = {astro-ph},
       adsurl = {https://ui.adsabs.harvard.edu/abs/2003ApJ...593..435M}
}

@ARTICLE{Hameury2020,
       author = {{Hameury}, J.~M.},
        title = "{A review of the disc instability model for dwarf novae, soft X-ray transients and related objects}",
      journal = {Advances in Space Research},
         year = 2020,
        month = sep,
       volume = {66},
       number = {5},
        pages = {1004-1024},
          doi = {10.1016/j.asr.2019.10.022},
archivePrefix = {arXiv},
       eprint = {1910.01852},
 primaryClass = {astro-ph.SR},
       adsurl = {https://ui.adsabs.harvard.edu/abs/2020AdSpR..66.1004H}
}

@ARTICLE{Raj2021,
       author = {{Raj}, A. and {Nixon}, C.~J.},
        title = "{Disk Tearing: Implications for Black Hole Accretion and AGN Variability}",
      journal = {\apj},
         year = 2021,
        month = mar,
       volume = {909},
       number = {1},
          eid = {82},
        pages = {82},
          doi = {10.3847/1538-4357/abdc25},
archivePrefix = {arXiv},
       eprint = {2101.05825},
 primaryClass = {astro-ph.HE},
       adsurl = {https://ui.adsabs.harvard.edu/abs/2021ApJ...909...82R}
}

@ARTICLE{Yao2026,
       author = {{Yao}, Philippe Z. and {Quataert}, Eliot},
        title = "{Mass Transfer in Tidally Heated Stars Orbiting Massive Black Holes and Implications for Repeating Nuclear Transients}",
      journal = {The Open Journal of Astrophysics},
         year = 2026,
        month = jun,
       volume = {9},
        pages = {64077},
          doi = {10.33232/001c.164077},
archivePrefix = {arXiv},
       eprint = {2505.10611},
 primaryClass = {astro-ph.HE},
       adsurl = {https://ui.adsabs.harvard.edu/abs/2026OJAp....964077Y}
}

@ARTICLE{Shen2014,
       author = {{Shen}, Rong-Feng and {Matzner}, Christopher D.},
        title = "{Evolution of Accretion Disks in Tidal Disruption Events}",
      journal = {\apj},
         year = 2014,
        month = apr,
       volume = {784},
       number = {2},
          eid = {87},
        pages = {87},
          doi = {10.1088/0004-637X/784/2/87},
archivePrefix = {arXiv},
       eprint = {1305.5570},
 primaryClass = {astro-ph.HE},
       adsurl = {https://ui.adsabs.harvard.edu/abs/2014ApJ...784...87S}
}

@ARTICLE{Piro2025,
       author = {{Piro}, Anthony L. and {Mockler}, Brenna},
        title = "{Late-time Evolution and Instabilities of Tidal Disruption Disks}",
      journal = {\apj},
         year = 2025,
        month = may,
       volume = {985},
       number = {1},
          eid = {77},
        pages = {77},
          doi = {10.3847/1538-4357/adc729},
archivePrefix = {arXiv},
       eprint = {2412.01922},
 primaryClass = {astro-ph.HE},
       adsurl = {https://ui.adsabs.harvard.edu/abs/2025ApJ...985...77P}
}

@ARTICLE{Nealon2015,
       author = {{Nealon}, Rebecca and {Price}, Daniel J. and {Nixon}, Chris J.},
        title = "{On the Bardeen-Petterson effect in black hole accretion discs}",
      journal = {\mnras},
         year = 2015,
        month = apr,
       volume = {448},
       number = {2},
        pages = {1526-1540},
          doi = {10.1093/mnras/stv014},
archivePrefix = {arXiv},
       eprint = {1501.01687},
 primaryClass = {astro-ph.HE},
       adsurl = {https://ui.adsabs.harvard.edu/abs/2015MNRAS.448.1526N}
}

@ARTICLE{Nixon2012,
       author = {{Nixon}, Chris and {King}, Andrew and {Price}, Daniel and {Frank}, Juhan},
        title = "{Tearing up the Disk: How Black Holes Accrete}",
      journal = {\apjl},
         year = 2012,
        month = oct,
       volume = {757},
       number = {2},
          eid = {L24},
        pages = {L24},
          doi = {10.1088/2041-8205/757/2/L24},
archivePrefix = {arXiv},
       eprint = {1209.1393},
 primaryClass = {astro-ph.HE},
       adsurl = {https://ui.adsabs.harvard.edu/abs/2012ApJ...757L..24N}
}

@ARTICLE{Wang_2025,
       author = {{Wang}, Yibo and {Wang}, Tingui and {Huang}, Shifeng and {Zhu}, Jiazheng and {Jiang}, Ning and {Lu}, Wenbin and {Shen}, Rongfeng and {Zhong}, Shiyan and {Lai}, Dong and {Yang}, Yi and et al.},
        title = "{A Star's Death by a Thousand Cuts: The Runaway Periodic Eruptions of AT2023uqm}",
      journal = {arXiv e-prints},
         year = 2025,
        month = oct,
          eid = {arXiv:2510.26561},
        pages = {arXiv:2510.26561},
          doi = {10.48550/arXiv.2510.26561},
archivePrefix = {arXiv},
       eprint = {2510.26561},
 primaryClass = {astro-ph.HE},
       adsurl = {https://scixplorer.org/abs/2025arXiv251026561W}
}

@INCOLLECTION{Lu_22,
       author = {{Lu}, Wenbin},
        title = "{Accretion Disk Evolution in Tidal Disruption Events}",
    booktitle = {Handbook of X-ray and Gamma-ray Astrophysics},
         year = 2022,
       editor = {{Bambi}, Cosimo and {Sangangelo}, Andrea},
          eid = {3},
        pages = {3},
          doi = {10.1007/978-981-16-4544-0_127-1},
       adsurl = {https://scixplorer.org/abs/2022hxga.book....3L}
}

@ARTICLE{Sadowski2016,
       author = {{S{\k{a}}dowski}, Aleksander},
        title = "{Thin accretion discs are stabilized by a strong magnetic field}",
      journal = {\mnras},
         year = 2016,
        month = jul,
       volume = {459},
       number = {4},
        pages = {4397-4407},
          doi = {10.1093/mnras/stw913},
archivePrefix = {arXiv},
       eprint = {1601.06785},
 primaryClass = {astro-ph.HE},
       adsurl = {https://scixplorer.org/abs/2016MNRAS.459.4397S}
}

@ARTICLE{Jiang2013,
       author = {{Jiang}, Yan-Fei and {Stone}, James M. and {Davis}, Shane W.},
        title = "{On the Thermal Stability of Radiation-dominated Accretion Disks}",
      journal = {\apj},
         year = 2013,
        month = nov,
       volume = {778},
       number = {1},
          eid = {65},
        pages = {65},
          doi = {10.1088/0004-637X/778/1/65},
archivePrefix = {arXiv},
       eprint = {1309.5646},
 primaryClass = {astro-ph.HE},
       adsurl = {https://scixplorer.org/abs/2013ApJ...778...65J}
}

@ARTICLE{Reid_14,
       author = {{Reid}, M.~J. and {McClintock}, J.~E. and {Steiner}, J.~F. and {Steeghs}, D. and {Remillard}, R.~A. and {Dhawan}, V. and {Narayan}, R.},
        title = "{A Parallax Distance to the Microquasar GRS 1915+105 and a Revised Estimate of its Black Hole Mass}",
      journal = {\apj},
         year = 2014,
        month = nov,
       volume = {796},
       number = {1},
          eid = {2},
        pages = {2},
          doi = {10.1088/0004-637X/796/1/2},
archivePrefix = {arXiv},
       eprint = {1409.2453},
 primaryClass = {astro-ph.GA},
       adsurl = {https://scixplorer.org/abs/2014ApJ...796....2R}
}

@ARTICLE{Linial_Metzger_24b,
       author = {{Linial}, Itai and {Metzger}, Brian D.},
        title = "{Coupled Disk-star Evolution in Galactic Nuclei and the Lifetimes of QPE Sources}",
      journal = {\apj},
         year = 2024,
        month = oct,
       volume = {973},
       number = {2},
          eid = {101},
        pages = {101},
          doi = {10.3847/1538-4357/ad639e},
archivePrefix = {arXiv},
       eprint = {2404.12421},
 primaryClass = {astro-ph.HE},
       adsurl = {https://scixplorer.org/abs/2024ApJ...973..101L}
}

@article{Bandopadhyay2024,
       author = {{Bandopadhyay}, Ananya and {Fancher}, Julia and {Athian}, Aluel and {Indelicato}, Valentino and {Kapalanga}, Sarah and {Kumah}, Angela and {Paradiso}, Daniel A. and {Todd}, Matthew and {Coughlin}, Eric R. and {Nixon}, C.~J.},
        title = "{The Peak of the Fallback Rate from Tidal Disruption Events: Dependence on Stellar Type}",
      journal = {\apjl},
         year = 2024,
        month = jan,
       volume = {961},
       number = {1},
          eid = {L2},
        pages = {L2},
          doi = {10.3847/2041-8213/ad0388},
archivePrefix = {arXiv},
       eprint = {2310.11496},
 primaryClass = {astro-ph.HE},
       adsurl = {https://ui.adsabs.harvard.edu/abs/2024ApJ...961L...2B}
}

@ARTICLE{Arcodia2024,
       author = {{Arcodia}, R. and {Linial}, I. and {Miniutti}, G. and {Franchini}, A. and {Giustini}, M. and {Bonetti}, M. and {Sesana}, A. and {Soria}, R. and {Chakraborty}, J. and {Dotti}, M. and et al.},
        title = "{Ticking away: The long-term X-ray timing and spectral evolution of eRO-QPE2}",
      journal = {\aap},
         year = 2024,
        month = oct,
       volume = {690},
          eid = {A80},
        pages = {A80},
          doi = {10.1051/0004-6361/202451218},
archivePrefix = {arXiv},
       eprint = {2406.17020},
 primaryClass = {astro-ph.HE},
       adsurl = {https://ui.adsabs.harvard.edu/abs/2024A&A...690A..80A}
}

@ARTICLE{Parra2025,
       author = {{Parra}, M. and {Bianchi}, S. and {Petrucci}, P.-O. and {Bouchet}, T. and {Shidatsu}, M. and {Capitanio}, F. and {Dov{\v{c}}iak}, M. and {Russell}, T.~D. and {Gianolli}, V.~E. and {Carotenuto}, F.},
        title = "{20 years of disk winds in 4U 1630{\ensuremath{-}}47: I. Long-term behavior and influence of hard X-rays}",
      journal = {\aap},
         year = 2025,
        month = sep,
       volume = {701},
          eid = {A292},
        pages = {A292},
          doi = {10.1051/0004-6361/202554976},
archivePrefix = {arXiv},
       eprint = {2504.00991},
 primaryClass = {astro-ph.HE},
       adsurl = {https://ui.adsabs.harvard.edu/abs/2025A&A...701A.292P}
}

@ARTICLE{Chakraborty2026,
       author = {{Chakraborty}, Joheen and {Mummery}, Andrew and {Quataert}, Eliot and {Arcodia}, Riccardo and {Linial}, Itai and {Kara}, Erin},
        title = "{Quasi-periodic eruption spectral-timing: EMRIs crossing warped accretion disks}",
      journal = {arXiv e-prints},
         year = 2026,
        month = oct,
          eid = {arXiv:2610.10110},
        pages = {arXiv:2610.10110},
          doi = {10.48550/arXiv.2610.10110},
archivePrefix = {arXiv},
       eprint = {2610.10110},
 primaryClass = {astro-ph.HE},
       adsurl = {https://ui.adsabs.harvard.edu/abs/2026arXiv261010110C}
}

@ARTICLE{Capitanio2015,
       author = {{Capitanio}, F. and {Campana}, R. and {De Cesare}, G. and {Ferrigno}, C.},
        title = "{Missing hard states and regular outbursts: the puzzling case of the black hole candidate 4U 1630-472}",
      journal = {\mnras},
         year = 2015,
        month = jul,
       volume = {450},
       number = {4},
        pages = {3840-3854},
          doi = {10.1093/mnras/stv687},
archivePrefix = {arXiv},
       eprint = {1505.04034},
 primaryClass = {astro-ph.HE},
       adsurl = {https://ui.adsabs.harvard.edu/abs/2015MNRAS.450.3840C}
}

@ARTICLE{Cannizzo1992,
       author = {{Cannizzo}, John K. and {Mattei}, Janet A.},
        title = "{On the Long-Term Behavior of SS Cygni}",
      journal = {\apj},
         year = 1992,
        month = dec,
       volume = {401},
        pages = {642},
          doi = {10.1086/172092},
       adsurl = {https://ui.adsabs.harvard.edu/abs/1992ApJ...401..642C}
}

@ARTICLE{Dodd2025,
       author = {{Dodd}, Sierra A. and {Huang}, Xiaoshan and {Davis}, Shane W. and {Ramirez-Ruiz}, Enrico},
        title = "{Perturbing AGN Accretion Disks with Stars and Moderately Massive Black Holes: Implications for Changing-Look AGN and Quasi-Periodic Eruptions}",
      journal = {arXiv e-prints},
         year = 2025,
        month = jun,
          eid = {arXiv:2506.19900},
        pages = {arXiv:2506.19900},
          doi = {10.48550/arXiv.2506.19900},
archivePrefix = {arXiv},
       eprint = {2506.19900},
 primaryClass = {astro-ph.HE},
       adsurl = {https://ui.adsabs.harvard.edu/abs/2025arXiv250619900D}
}

@ARTICLE{Coughlin2025,
       author = {{Coughlin}, Eric R. and {Nixon}, C.~J.},
        title = "{What's kickin' in partial tidal disruption events?}",
      journal = {\mnras},
         year = 2025,
        month = sep,
       volume = {542},
       number = {1},
        pages = {L110-L116},
          doi = {10.1093/mnrasl/slaf076},
archivePrefix = {arXiv},
       eprint = {2503.19018},
 primaryClass = {astro-ph.HE},
       adsurl = {https://ui.adsabs.harvard.edu/abs/2025MNRAS.542L.110C}
}

@ARTICLE{Kaaz2026,
       author = {{Kaaz}, Nicholas and {Liska}, Matthew and {Ward}, Charlotte and {Davelaar}, Jordy},
        title = "{Changing-look Active Galactic Nuclei Powered by Disk Tearing}",
      journal = {\apj},
         year = 2026,
        month = jun,
       volume = {1003},
       number = {2},
          eid = {161},
        pages = {161},
          doi = {10.3847/1538-4357/ae665a},
archivePrefix = {arXiv},
       eprint = {2511.09626},
 primaryClass = {astro-ph.HE},
       adsurl = {https://ui.adsabs.harvard.edu/abs/2026ApJ..1003..161K}
}

@ARTICLE{Hinkle2026,
       author = {{Hinkle}, Jason T. and {Liu}, Chang and {Miller}, Adam A. and {Chen}, Ping and {Auchettl}, Katie and {Shappee}, Benjamin J. and {Kochanek}, Christopher S. and {Stanek}, K.~Z. and {Thompson}, Todd A.},
        title = "{A Disappearing Act: Constraints From ``Missing'' Flares of Repeating Partial TDE Candidates}",
      journal = {arXiv e-prints},
         year = 2026,
        month = jun,
          eid = {arXiv:2606.06578},
        pages = {arXiv:2606.06578},
          doi = {10.48550/arXiv.2606.06578},
archivePrefix = {arXiv},
       eprint = {2606.06578},
 primaryClass = {astro-ph.HE},
       adsurl = {https://ui.adsabs.harvard.edu/abs/2026arXiv260606578H}
}

@ARTICLE{Makrygianni2025,
       author = {{Makrygianni}, Lydia and {Arcavi}, Iair and {Newsome}, Megan and {Bandopadhyay}, Ananya and {Coughlin}, Eric R. and {Linial}, Itai and {Mockler}, Brenna and {Quataert}, Eliot and {Nixon}, Chris and {Godson}, Benjamin and {Pursiainen}, Miika and {Leloudas}, Giorgos and {French}, K. Decker and {Zitrin}, Adi and {Faris}, Sara and {Lam}, Marco C. and {Horesh}, Assaf and {Sfaradi}, Itai and {Fausnaugh}, Michael and {Nakar}, Ehud and {Ackley}, Kendall and {Andrews}, Moira and {Charalampopoulos}, Panos and {Davies}, Benjamin D.~R. and {Dgany}, Yael and {Dyer}, Martin J. and {Farah}, Joseph and {Fender}, Rob and {Green}, David A. and {Howell}, D. Andrew and {Killestein}, Thomas and {Koivisto}, Niilo and {Lyman}, Joseph and {McCully}, Curtis and {Mitchell}, Morgan A. and {Padilla Gonzalez}, Estefania and {Rhodes}, Lauren and {Sahu}, Anwesha and {Terreran}, Giacomo and {Warwick}, Ben},
        title = "{The Double Tidal Disruption Event AT 2022dbl Implies that at Least Some ``Standard'' Optical Tidal Disruption Events Are Partial Disruptions}",
      journal = {\apjl},
         year = 2025,
        month = jul,
       volume = {987},
       number = {1},
          eid = {L20},
        pages = {L20},
          doi = {10.3847/2041-8213/ade155},
archivePrefix = {arXiv},
       eprint = {2505.16867},
 primaryClass = {astro-ph.HE},
       adsurl = {https://ui.adsabs.harvard.edu/abs/2025ApJ...987L..20M}
}

@ARTICLE{Somalwar2025,
       author = {{Somalwar}, Jean J. and {Ravi}, Vikram and {Yao}, Yuhan and {Guolo}, Muryel and {Graham}, Matthew and {Hammerstein}, Erica and {Lu}, Wenbin and {Nicholl}, Matt and {Sharma}, Yashvi and {Stein}, Robert and {van Velzen}, Sjoert and {Bellm}, Eric C. and {Coughlin}, Michael W. and {Groom}, Steven L. and {Masci}, Frank J. and {Riddle}, Reed},
        title = "{The First Systematically Identified Repeating Partial Tidal Disruption Event}",
      journal = {\apj},
         year = 2025,
        month = jun,
       volume = {985},
       number = {2},
          eid = {175},
        pages = {175},
          doi = {10.3847/1538-4357/adcc19},
archivePrefix = {arXiv},
       eprint = {2310.03782},
 primaryClass = {astro-ph.HE},
       adsurl = {https://ui.adsabs.harvard.edu/abs/2025ApJ...985..175S}
}

@ARTICLE{Bandopadhyay2025,
       author = {{Bandopadhyay}, Ananya and {Coughlin}, Eric R. and {Nixon}, C.~J.},
        title = "{Repeated Tidal Interactions Between Stars and Supermassive Black Holes: Mass Transfer, Stability, and Implications for Repeating Partial Tidal Disruption Events}",
      journal = {\apj},
         year = 2025,
        month = jul,
       volume = {987},
       number = {1},
          eid = {16},
        pages = {16},
          doi = {10.3847/1538-4357/add9a5},
archivePrefix = {arXiv},
       eprint = {2504.18614},
 primaryClass = {astro-ph.HE},
       adsurl = {https://ui.adsabs.harvard.edu/abs/2025ApJ...987...16B}
}

@ARTICLE{Winter-Granic_26,
       author = {{Winter-Granic}, Mila and {Quataert}, Eliot},
        title = "{Viscously Spreading Accretion Disks around Black Holes: Implications for TDEs, LFBOTs and other Transients}",
      journal = {The Open Journal of Astrophysics},
         year = 2026,
        month = jul,
       volume = {9},
        pages = {65434},
          doi = {10.33232/001c.165434},
archivePrefix = {arXiv},
       eprint = {2512.09017},
 primaryClass = {astro-ph.HE},
       adsurl = {https://ui.adsabs.harvard.edu/abs/2026OJAp....965434W}
}

@ARTICLE{Baldini_26,
       author = {{Baldini}, P. and {Rau}, A. and {Merloni}, A. and {Trakhtenbrot}, B. and {Arcodia}, R. and {Giustini}, M. and {Miniutti}, G. and {Brennan}, S.~J. and {Freyberg}, M. and {S{\'a}nchez-S{\'a}ez}, P. and {Grotova}, I. and {Liu}, Z. and {Lian}, T. and {Nandra}, K.},
        title = "{Discovery of crested quasi-periodic eruptions following the most luminous SRG/eROSITA tidal disruption event}",
      journal = {\aap},
         year = 2026,
        month = feb,
       volume = {706},
          eid = {L15},
        pages = {L15},
          doi = {10.1051/0004-6361/202558241},
archivePrefix = {arXiv},
       eprint = {2602.03932},
 primaryClass = {astro-ph.HE},
       adsurl = {https://ui.adsabs.harvard.edu/abs/2026A&A...706L..15B}
}

@ARTICLE{Kaaz2023,
       author = {{Kaaz}, Nicholas and {Liska}, Matthew T.~P. and {Jacquemin-Ide}, Jonatan and {Andalman}, Zachary L. and {Musoke}, Gibwa and {Tchekhovskoy}, Alexander and {Porth}, Oliver},
        title = "{Nozzle Shocks, Disk Tearing, and Streamers Drive Rapid Accretion in 3D GRMHD Simulations of Warped Thin Disks}",
      journal = {\apj},
         year = 2023,
        month = sep,
       volume = {955},
       number = {1},
          eid = {72},
        pages = {72},
          doi = {10.3847/1538-4357/ace051},
archivePrefix = {arXiv},
       eprint = {2210.10053},
 primaryClass = {astro-ph.HE},
       adsurl = {https://ui.adsabs.harvard.edu/abs/2023ApJ...955...72K}
}

@ARTICLE{Huang2023,
       author = {{Huang}, Jiahui and {Jiang}, Yan-Fei and {Feng}, Hua and {Davis}, Shane W. and {Stone}, James M. and {Middleton}, Matthew J.},
        title = "{Global 3D Radiation Magnetohydrodynamic Simulations of Accretion onto a Stellar-mass Black Hole at Sub- and Near-critical Accretion Rates}",
      journal = {\apj},
         year = 2023,
        month = mar,
       volume = {945},
       number = {1},
          eid = {57},
        pages = {57},
          doi = {10.3847/1538-4357/acb6fc},
archivePrefix = {arXiv},
       eprint = {2301.12679},
 primaryClass = {astro-ph.HE},
       adsurl = {https://ui.adsabs.harvard.edu/abs/2023ApJ...945...57H}
}

@ARTICLE{Yao2025,
       author = {{Yao}, Philippe Z. and {Quataert}, Eliot and {Jiang}, Yan-Fei and {Lu}, Wenbin and {White}, Christopher J.},
        title = "{Star{\ensuremath{-}}Disk Collisions: Implications for Quasi-periodic Eruptions and Other Transients near Supermassive Black Holes}",
      journal = {\apj},
         year = 2025,
        month = jan,
       volume = {978},
       number = {1},
          eid = {91},
        pages = {91},
          doi = {10.3847/1538-4357/ad8911},
archivePrefix = {arXiv},
       eprint = {2407.14578},
 primaryClass = {astro-ph.HE},
       adsurl = {https://ui.adsabs.harvard.edu/abs/2025ApJ...978...91Y}
}

@ARTICLE{Mummery2026,
       author = {{Mummery}, Andrew},
        title = "{Collisions with tidal disruption event discs: implications for quasi-periodic X-ray eruptions}",
      journal = {\mnras},
         year = 2026,
        month = nov,
       volume = {552},
       number = {3},
          eid = {staf1658},
        pages = {staf1658},
          doi = {10.1093/mnras/staf1658},
       adsurl = {https://ui.adsabs.harvard.edu/abs/2026MNRAS.552f1658M}
}

@ARTICLE{Linial2025,
       author = {{Linial}, Itai and {Metzger}, Brian D. and {Quataert}, Eliot},
        title = "{QPEs from EMRI Debris Streams Impacting Accretion Disks in Galactic Nuclei}",
      journal = {\apj},
         year = 2025,
        month = oct,
       volume = {991},
       number = {2},
          eid = {147},
        pages = {147},
          doi = {10.3847/1538-4357/adfa0e},
archivePrefix = {arXiv},
       eprint = {2506.10096},
 primaryClass = {astro-ph.HE},
       adsurl = {https://ui.adsabs.harvard.edu/abs/2025ApJ...991..147L}
}

@ARTICLE{Miniutti_23,
       author = {{Miniutti}, G. and {Giustini}, M. and {Arcodia}, R. and {Saxton}, R.~D. and {Chakraborty}, J. and {Read}, A.~M. and {Kara}, E.},
        title = "{Alive and kicking: A new QPE phase in GSN 069 revealing a quiescent luminosity threshold for QPEs}",
      journal = {\aap},
         year = 2023,
        month = jun,
       volume = {674},
          eid = {L1},
        pages = {L1},
          doi = {10.1051/0004-6361/202346653},
       adsurl = {https://ui.adsabs.harvard.edu/abs/2023A&A...674L...1M}
}

@ARTICLE{Kaur2023,
       author = {{Kaur}, Karamveer and {Stone}, Nicholas C. and {Gilbaum}, Shmuel},
        title = "{Magnetically dominated discs in tidal disruption events and quasi-periodic eruptions}",
      journal = {\mnras},
         year = 2023,
        month = sep,
       volume = {524},
       number = {1},
        pages = {1269-1290},
          doi = {10.1093/mnras/stad1894},
archivePrefix = {arXiv},
       eprint = {2211.00704},
 primaryClass = {astro-ph.HE},
       adsurl = {https://ui.adsabs.harvard.edu/abs/2023MNRAS.524.1269K}
}

@ARTICLE{Nicholl2024,
       author = {{Nicholl}, M. and {Pasham}, D.~R. and {Mummery}, A. and {Guolo}, M. and {Gendreau}, K. and {Dewangan}, G.~C. and {Ferrara}, E.~C. and {Remillard}, R. and {Bonnerot}, C. and {Chakraborty}, J. and {Hajela}, A. and {Dhillon}, V.~S. and {Gillan}, A.~F. and {Greenwood}, J. and {Huber}, M.~E. and {Janiuk}, A. and {Salvesen}, G. and {van Velzen}, S. and {Aamer}, A. and {Alexander}, K.~D. and {Angus}, C.~R. and {Arzoumanian}, Z. and {Auchettl}, K. and {Berger}, E. and {de Boer}, T. and {Cendes}, Y. and {Chambers}, K.~C. and {Chen}, T.-W. and {Chornock}, R. and {Fulton}, M.~D. and {Gao}, H. and {Gillanders}, J.~H. and {Gomez}, S. and {Gompertz}, B.~P. and {Fabian}, A.~C. and {Herman}, J. and {Ingram}, A. and {Kara}, E. and {Laskar}, T. and {Lawrence}, A. and {Lin}, C.-C. and {Lowe}, T.~B. and {Magnier}, E.~A. and {Margutti}, R. and {McGee}, S.~L. and {Minguez}, P. and {Moore}, T. and {Nathan}, E. and {Oates}, S.~R. and {Patra}, K.~C. and {Ramsden}, P. and {Ravi}, V. and {Ridley}, E.~J. and {Sheng}, X. and {Smartt}, S.~J. and {Smith}, K.~W. and {Srivastav}, S. and {Stein}, R. and {Stevance}, H.~F. and {Turner}, S.~G.~D. and {Wainscoat}, R.~J. and {Weston}, J. and {Wevers}, T. and {Young}, D.~R.},
        title = "{Quasi-periodic X-ray eruptions years after a nearby tidal disruption event}",
      journal = {\nat},
         year = 2024,
        month = oct,
       volume = {634},
       number = {8035},
        pages = {804-808},
          doi = {10.1038/s41586-024-08023-6},
archivePrefix = {arXiv},
       eprint = {2409.02181},
 primaryClass = {astro-ph.HE},
       adsurl = {https://ui.adsabs.harvard.edu/abs/2024Natur.634..804N}
}

@ARTICLE{Evans_2023,
       author = {{Evans}, P.~A. and {Nixon}, C.~J. and {Campana}, S. and {Charalampopoulos}, P. and {Perley}, D.~A. and {Breeveld}, A.~A. and {Page}, K.~L. and {Oates}, S.~R. and {Eyles-Ferris}, R.~A.~J. and {Malesani}, D.~B. and {Izzo}, L. and {Goad}, M.~R. and {O'Brien}, P.~T. and {Osborne}, J.~P. and {Sbarufatti}, B.},
        title = "{Monthly quasi-periodic eruptions from repeated stellar disruption by a massive black hole}",
      journal = {Nature Astronomy},
         year = 2023,
        month = nov,
       volume = {7},
        pages = {1368-1375},
          doi = {10.1038/s41550-023-02073-y},
archivePrefix = {arXiv},
       eprint = {2309.02500},
 primaryClass = {astro-ph.HE},
       adsurl = {https://ui.adsabs.harvard.edu/abs/2023NatAs...7.1368E}
}

@ARTICLE{Arcodia_26,
       author = {{Arcodia}, R. and {Miniutti}, G. and {Chakraborty}, J. and {Franchini}, A. and {Giustini}, M. and {Linial}, I. and {Mummery}, A. and {Bertassi}, L. and {Bonetti}, M. and {Kara}, E. and et al.},
        title = "{Even a Precessing Clock Is Right Twice per Orbit{\textemdash}The Superperiods of eRO-QPE2 and Challenges for Quasiperiodic Eruption Orbital Models}",
      journal = {\apj},
         year = 2026,
        month = jun,
       volume = {1003},
       number = {2},
          eid = {148},
        pages = {148},
          doi = {10.3847/1538-4357/ae6078},
archivePrefix = {arXiv},
       eprint = {2604.09788},
 primaryClass = {astro-ph.HE},
       adsurl = {https://scixplorer.org/abs/2026ApJ..1003..148A}
}

@ARTICLE{Pasham_2024,
       author = {{Pasham}, Dheeraj and {Coughlin}, Eric and {Nixon}, Chris and {Zajacek}, Michal and {Sukova}, Petra and {Karas}, Vladimir and {Wevers}, Thomas and {Tombesi}, Francesco},
        title = "{Repeated Partial Tidal Disruptions and Quasi-Periodic Eruptions in SwJ023017.0+283603}",
      journal = {arXiv e-prints},
         year = 2024,
        month = nov,
          eid = {arXiv:2411.05948},
        pages = {arXiv:2411.05948},
          doi = {10.48550/arXiv.2411.05948},
archivePrefix = {arXiv},
       eprint = {2411.05948},
 primaryClass = {astro-ph.HE},
       adsurl = {https://scixplorer.org/abs/2024arXiv241105948P}
}

@ARTICLE{Guolo_2024,
       author = {{Guolo}, Muryel and {Pasham}, Dheeraj R. and {Zaja{\v{c}}ek}, Michal and {Coughlin}, Eric R. and {Gezari}, Suvi and {Sukov{\'a}}, Petra and {Wevers}, Thomas and {Witzany}, Vojt{\v{e}}ch and {Tombesi}, Francesco and {van Velzen}, Sjoert and {Alexander}, Kate D. and {Yao}, Yuhan and {Arcodia}, Riccardo and {Karas}, Vladim{\'\i}r and {Miller-Jones}, James C.~A. and {Remillard}, Ronald and {Gendreau}, Keith and {Ferrara}, Elizabeth C.},
        title = "{X-ray eruptions every 22 days from the nucleus of a nearby galaxy}",
      journal = {Nature Astronomy},
         year = 2024,
        month = mar,
       volume = {8},
        pages = {347-358},
          doi = {10.1038/s41550-023-02178-4},
archivePrefix = {arXiv},
       eprint = {2309.03011},
 primaryClass = {astro-ph.HE},
       adsurl = {https://ui.adsabs.harvard.edu/abs/2024NatAs...8..347G}
}

@ARTICLE{Begelman2007,
       author = {{Begelman}, M.~C. and {Pringle}, J.~E.},
        title = "{Accretion discs with strong toroidal magnetic fields}",
      journal = {\mnras},
         year = 2007,
        month = mar,
       volume = {375},
       number = {3},
        pages = {1070-1076},
          doi = {10.1111/j.1365-2966.2006.11372.x},
archivePrefix = {arXiv},
       eprint = {astro-ph/0612300},
 primaryClass = {astro-ph},
       adsurl = {https://ui.adsabs.harvard.edu/abs/2007MNRAS.375.1070B}
}

@ARTICLE{Arcodia_2021,
       author = {{Arcodia}, R. and {Merloni}, A. and {Nandra}, K. and {Buchner}, J. and {Salvato}, M. and {Pasham}, D. and {Remillard}, R. and {Comparat}, J. and {Lamer}, G. and {Ponti}, G. and {Malyali}, A. and {Wolf}, J. and {Arzoumanian}, Z. and {Bogensberger}, D. and {Buckley}, D.~A.~H. and {Gendreau}, K. and {Gromadzki}, M. and {Kara}, E. and {Krumpe}, M. and {Markwardt}, C. and {Ramos-Ceja}, M.~E. and {Rau}, A. and {Schramm}, M. and {Schwope}, A.},
        title = "{X-ray quasi-periodic eruptions from two previously quiescent galaxies}",
      journal = {\nat},
         year = 2021,
        month = apr,
       volume = {592},
       number = {7856},
        pages = {704-707},
          doi = {10.1038/s41586-021-03394-6},
archivePrefix = {arXiv},
       eprint = {2104.13388},
 primaryClass = {astro-ph.HE},
       adsurl = {https://ui.adsabs.harvard.edu/abs/2021Natur.592..704A}
}

@ARTICLE{Chakraborty_2021,
       author = {{Chakraborty}, Joheen and {Kara}, Erin and {Masterson}, Megan and {Giustini}, Margherita and {Miniutti}, Giovanni and {Saxton}, Richard},
        title = "{Possible X-Ray Quasi-periodic Eruptions in a Tidal Disruption Event Candidate}",
      journal = {\apjl},
         year = 2021,
        month = nov,
       volume = {921},
       number = {2},
          eid = {L40},
        pages = {L40},
          doi = {10.3847/2041-8213/ac313b},
archivePrefix = {arXiv},
       eprint = {2110.10786},
 primaryClass = {astro-ph.HE},
       adsurl = {https://ui.adsabs.harvard.edu/abs/2021ApJ...921L..40C}
}

@ARTICLE{Miniutti_2019,
       author = {{Miniutti}, G. and {Saxton}, R.~D. and {Giustini}, M. and {Alexander}, K.~D. and {Fender}, R.~P. and {Heywood}, I. and {Monageng}, I. and {Coriat}, M. and {Tzioumis}, A.~K. and {Read}, A.~M. and {Knigge}, C. and {Gandhi}, P. and {Pretorius}, M.~L. and {Ag{\'\i}s-Gonz{\'a}lez}, B.},
        title = "{Nine-hour X-ray quasi-periodic eruptions from a low-mass black hole galactic nucleus}",
      journal = {\nat},
         year = 2019,
        month = sep,
       volume = {573},
       number = {7774},
        pages = {381-384},
          doi = {10.1038/s41586-019-1556-x},
archivePrefix = {arXiv},
       eprint = {1909.04693},
 primaryClass = {astro-ph.HE},
       adsurl = {https://ui.adsabs.harvard.edu/abs/2019Natur.573..381M}
}

@ARTICLE{Guo_26,
       author = {{Guo}, Hengxiao and {Yan}, Zhen and {Li}, Ya-Ping and {Chakraborty}, Joheen and {S{\'a}nchez-S{\'a}ez}, Paula and {Hern{\'a}ndez-Garc{\'\i}a}, Lorena and {Zhang}, Wenda and {Sun}, Jingbo and {Li}, Shuang-Liang and {Deng}, Hongping and {Zuo}, Wenwen and {Tagawa}, Hiromichi and {Pan}, Xin and {Zhang}, Minghao and {Ar{\'e}valo}, Patricia and {Lira}, Paulina and {Jin}, Chichuan and {Gu}, Minfeng},
        title = "{Evidence for a Delayed Ultraviolet Counterpart to X-Ray Quasiperiodic Eruptions in Ansky}",
      journal = {\apjl},
         year = 2026,
        month = apr,
       volume = {1000},
       number = {2},
          eid = {L57},
        pages = {L57},
          doi = {10.3847/2041-8213/ae524b},
archivePrefix = {arXiv},
       eprint = {2603.02517},
 primaryClass = {astro-ph.HE},
       adsurl = {https://ui.adsabs.harvard.edu/abs/2026ApJ..1000L..57G}
}

@ARTICLE{Chakraborty_26b,
       author = {{Chakraborty}, Joheen and {Kara}, Erin and {Lu}, Wenbin and {Metzger}, Brian D. and {Kosec}, Peter and {Arcodia}, Riccardo and {Linial}, Itai and {Aspegren}, Olivia and {Behar}, Ehud and {Bhattacharyya}, Sudip and {Giustini}, Margherita and {Hern{\'a}ndez-Garc{\'\i}a}, Lorena and {Kasen}, Daniel and {Miniutti}, Giovanni and {Paerels}, Frits and {Quintin}, Erwan and {Ricci}, Claudio and {Rogantini}, Daniele and {S{\'a}nchez-S{\'a}ez}, Paula and {Zaidouni}, Fatima},
        title = "{Relativistic Outflows Power a Quasi-periodic Eruption: Constraints on Energetics, Mass Loss, and Emission Mechanisms}",
      journal = {\apjl},
         year = 2026,
        month = oct,
       volume = {1010},
       number = {2},
          eid = {L37},
        pages = {L37},
          doi = {10.3847/2041-8213/aeb009},
       adsurl = {https://ui.adsabs.harvard.edu/abs/2026ApJ..1010L..37C}
}

@ARTICLE{Giustini_2020,
       author = {{Giustini}, Margherita and {Miniutti}, Giovanni and {Saxton}, Richard D.},
        title = "{X-ray quasi-periodic eruptions from the galactic nucleus of RX J1301.9+2747}",
      journal = {\aap},
         year = 2020,
        month = apr,
       volume = {636},
          eid = {L2},
        pages = {L2},
          doi = {10.1051/0004-6361/202037610},
archivePrefix = {arXiv},
       eprint = {2002.08967},
 primaryClass = {astro-ph.HE},
       adsurl = {https://ui.adsabs.harvard.edu/abs/2020A&A...636L...2G}
}

@ARTICLE{King_2020,
       author = {{King}, Andrew},
        title = "{GSN 069 - A tidal disruption near miss}",
      journal = {\mnras},
         year = 2020,
        month = mar,
       volume = {493},
       number = {1},
        pages = {L120-L123},
          doi = {10.1093/mnrasl/slaa020},
archivePrefix = {arXiv},
       eprint = {2002.00970},
 primaryClass = {astro-ph.HE},
       adsurl = {https://ui.adsabs.harvard.edu/abs/2020MNRAS.493L.120K}
}

@ARTICLE{Krolik_Linial_2022,
       author = {{Krolik}, Julian H. and {Linial}, Itai},
        title = "{Quasi-Periodic Erupters: A Stellar Mass-Transfer Model for the Radiation}",
      journal = {arXiv e-prints},
         year = 2022,
        month = sep,
          eid = {arXiv:2209.02786},
        pages = {arXiv:2209.02786},
archivePrefix = {arXiv},
       eprint = {2209.02786},
 primaryClass = {astro-ph.HE},
       adsurl = {https://ui.adsabs.harvard.edu/abs/2022arXiv220902786K}
}

@ARTICLE{Metzger_2022,
       author = {{Metzger}, Brian D. and {Stone}, Nicholas C. and {Gilbaum}, Shmuel},
        title = "{Interacting Stellar EMRIs as Sources of Quasi-periodic Eruptions in Galactic Nuclei}",
      journal = {\apj},
         year = 2022,
        month = feb,
       volume = {926},
       number = {1},
          eid = {101},
        pages = {101},
          doi = {10.3847/1538-4357/ac3ee1},
archivePrefix = {arXiv},
       eprint = {2107.13015},
 primaryClass = {astro-ph.HE},
       adsurl = {https://ui.adsabs.harvard.edu/abs/2022ApJ...926..101M}
}

@ARTICLE{Zhao_2021,
       author = {{Zhao}, Z.~Y. and {Wang}, Y.~Y. and {Zou}, Y.~C. and {Wang}, F.~Y. and {Dai}, Z.~G.},
        title = "{Quasi-periodic Eruptions from Helium Envelope of Hydrogen-deficient Stars Stripped by Supermassive Black Holes}",
      journal = {arXiv e-prints},
         year = 2021,
        month = sep,
          eid = {arXiv:2109.03471},
        pages = {arXiv:2109.03471},
archivePrefix = {arXiv},
       eprint = {2109.03471},
 primaryClass = {astro-ph.HE},
       adsurl = {https://ui.adsabs.harvard.edu/abs/2021arXiv210903471Z}
}

@ARTICLE{Guolo2024,
       author = {{Guolo}, Muryel and {Gezari}, Suvi and {Yao}, Yuhan and {van Velzen}, Sjoert and {Hammerstein}, Erica and {Cenko}, S. Bradley and {Tokayer}, Yarone M.},
        title = "{A Systematic Analysis of the X-Ray Emission in Optically Selected Tidal Disruption Events: Observational Evidence for the Unification of the Optically and X-Ray-selected Populations}",
      journal = {\apj},
         year = 2024,
        month = may,
       volume = {966},
       number = {2},
          eid = {160},
        pages = {160},
          doi = {10.3847/1538-4357/ad2f9f},
archivePrefix = {arXiv},
       eprint = {2308.13019},
 primaryClass = {astro-ph.HE},
       adsurl = {https://ui.adsabs.harvard.edu/abs/2024ApJ...966..160G}
}

@ARTICLE{Guolo_25,
       author = {{Guolo}, M. and {Mummery}, A. and {Wevers}, T. and {Nicholl}, M. and {Gezari}, S. and {Ingram}, A. and {Pasham}, D.~R.},
        title = "{Properties of the GSN 069 Accretion Disk from a Joint X-Ray and UV Spectral Analysis: Stress-testing Quasi-periodic Eruption Models}",
      journal = {\apj},
         year = 2025,
        month = jun,
       volume = {985},
       number = {2},
          eid = {146},
        pages = {146},
          doi = {10.3847/1538-4357/adcbac},
archivePrefix = {arXiv},
       eprint = {2501.03333},
 primaryClass = {astro-ph.HE},
       adsurl = {https://ui.adsabs.harvard.edu/abs/2025ApJ...985..146G}
}

@ARTICLE{Huang_25,
       author = {{Huang}, Xiaoshan and {Linial}, Itai and {Jiang}, Yan-Fei},
        title = "{Multiband Emission from Star─Disk Collisions and Implications for Quasiperiodic Eruptions}",
      journal = {\apj},
         year = 2025,
        month = nov,
       volume = {993},
       number = {2},
          eid = {186},
        pages = {186},
          doi = {10.3847/1538-4357/ae07ca},
archivePrefix = {arXiv},
       eprint = {2506.11231},
 primaryClass = {astro-ph.HE},
       adsurl = {https://ui.adsabs.harvard.edu/abs/2025ApJ...993..186H}
}

@ARTICLE{Ryu_24,
       author = {{Ryu}, Taeho and {McKernan}, Barry and {Ford}, K.~E. Saavik and {Cantiello}, Matteo and {Graham}, Matthew and {Stern}, Daniel and {Leigh}, Nathan W.~C.},
        title = "{In-plane tidal disruption of stars in discs of active galactic nuclei}",
      journal = {\mnras},
         year = 2024,
        month = jan,
       volume = {527},
       number = {3},
        pages = {8103-8117},
          doi = {10.1093/mnras/stad3487},
archivePrefix = {arXiv},
       eprint = {2310.00610},
 primaryClass = {astro-ph.HE},
       adsurl = {https://ui.adsabs.harvard.edu/abs/2024MNRAS.527.8103R}
}

@ARTICLE{Wevers_2025,
       author = {{Wevers}, T. and {Guolo}, M. and {Lockwood}, S. and {Mummery}, A. and {Pasham}, D.~R. and {Arcodia}, R.},
        title = "{Time-resolved Hubble Space Telescope UV Observations of an X-Ray Quasiperiodic Eruption Source}",
      journal = {\apjl},
         year = 2025,
        month = feb,
       volume = {980},
       number = {1},
          eid = {L1},
        pages = {L1},
          doi = {10.3847/2041-8213/adace9},
archivePrefix = {arXiv},
       eprint = {2501.03335},
 primaryClass = {astro-ph.HE},
       adsurl = {https://ui.adsabs.harvard.edu/abs/2025ApJ...980L...1W}
}

@ARTICLE{Chakraborty_25,
       author = {{Chakraborty}, Joheen and {Kara}, Erin and {Arcodia}, Riccardo and {Buchner}, Johannes and {Giustini}, Margherita and {Hern{\'a}ndez-Garc{\'\i}a}, Lorena and {Linial}, Itai and {Masterson}, Megan and {Miniutti}, Giovanni and {Mummery}, Andrew and {Panagiotou}, Christos and {Quintin}, Erwan and {S{\'a}nchez-S{\'a}ez}, Paula},
        title = "{Discovery of Quasiperiodic Eruptions in the Tidal Disruption Event and Extreme Coronal Line Emitter AT2022upj: Implications for the QPE/TDE Fraction and a Connection to ECLEs}",
      journal = {\apjl},
         year = 2025,
        month = apr,
       volume = {983},
       number = {2},
          eid = {L39},
        pages = {L39},
          doi = {10.3847/2041-8213/adc2f8},
archivePrefix = {arXiv},
       eprint = {2503.19013},
 primaryClass = {astro-ph.HE},
       adsurl = {https://ui.adsabs.harvard.edu/abs/2025ApJ...983L..39C}
}

@ARTICLE{Yao2026_streams,
       author = {{Yao}, Philippe Z. and {Quataert}, Eliot and {Jiang}, Yan-Fei and {Linial}, Itai},
        title = "{Star-Disk Collisions II: Debris Stream Dynamics and Implications for QPEs and Other Transients Near SMBHs}",
      journal = {arXiv e-prints},
         year = 2026,
        month = jul,
          eid = {arXiv:2607.08823},
        pages = {arXiv:2607.08823},
          doi = {10.48550/arXiv.2607.08823},
archivePrefix = {arXiv},
       eprint = {2607.08823},
 primaryClass = {astro-ph.HE},
       adsurl = {https://ui.adsabs.harvard.edu/abs/2026arXiv260708823Y}
}

@ARTICLE{Lu_Quataert_23,
       author = {{Lu}, Wenbin and {Quataert}, Eliot},
        title = "{Quasi-periodic eruptions from mildly eccentric unstable mass transfer in galactic nuclei}",
      journal = {\mnras},
         year = 2023,
        month = oct,
       volume = {524},
       number = {4},
        pages = {6247-6266},
          doi = {10.1093/mnras/stad2203},
archivePrefix = {arXiv},
       eprint = {2210.08023},
 primaryClass = {astro-ph.HE},
       adsurl = {https://ui.adsabs.harvard.edu/abs/2023MNRAS.524.6247L}
}

@ARTICLE{Abramowicz_88,
       author = {{Abramowicz}, M.~A. and {Czerny}, B. and {Lasota}, J.~P. and {Szuszkiewicz}, E.},
        title = "{Slim Accretion Disks}",
      journal = {\apj},
         year = 1988,
        month = sep,
       volume = {332},
        pages = {646},
          doi = {10.1086/166683},
       adsurl = {https://ui.adsabs.harvard.edu/abs/1988ApJ...332..646A}
}

@ARTICLE{Piran_78,
       author = {{Piran}, T.},
        title = "{The role of viscosity and cooling mechanisms in the stability of accretion disks.}",
      journal = {\apj},
         year = 1978,
        month = apr,
       volume = {221},
        pages = {652-660},
          doi = {10.1086/156069},
       adsurl = {https://ui.adsabs.harvard.edu/abs/1978ApJ...221..652P}
}

@ARTICLE{Roth2016,
       author = {{Roth}, Nathaniel and {Kasen}, Daniel and {Guillochon}, James and {Ramirez-Ruiz}, Enrico},
        title = "{The X-Ray through Optical Fluxes and Line Strengths of Tidal Disruption Events}",
      journal = {\apj},
         year = 2016,
        month = aug,
       volume = {827},
       number = {1},
          eid = {3},
        pages = {3},
          doi = {10.3847/0004-637X/827/1/3},
archivePrefix = {arXiv},
       eprint = {1510.08454},
 primaryClass = {astro-ph.HE},
       adsurl = {https://ui.adsabs.harvard.edu/abs/2016ApJ...827....3R}
}

@ARTICLE{Liu_obs_24,
       author = {{Liu}, Zhu and {Ryu}, Taeho and {Goodwin}, A.~J. and {Rau}, A. and {Homan}, D. and {Krumpe}, M. and {Merloni}, A. and {Grotova}, I. and {Anderson}, G.~E. and {Malyali}, A. and {Miller-Jones}, J.~C.~A.},
        title = "{Rapid evolution of the recurrence time in the repeating partial tidal disruption event eRASSt J045650.3‒203750}",
      journal = {\aap},
         year = 2024,
        month = mar,
       volume = {683},
          eid = {L13},
        pages = {L13},
          doi = {10.1051/0004-6361/202348682},
archivePrefix = {arXiv},
       eprint = {2401.14091},
 primaryClass = {astro-ph.HE},
       adsurl = {https://ui.adsabs.harvard.edu/abs/2024A&A...683L..13L}
}

@ARTICLE{Liu_obs_2023,
       author = {{Liu}, Z. and {Malyali}, A. and {Krumpe}, M. and {Homan}, D. and {Goodwin}, A.~J. and {Grotova}, I. and {Kawka}, A. and {Rau}, A. and {Merloni}, A. and {Anderson}, G.~E. and {Miller-Jones}, J.~C.~A. and {Markowitz}, A.~G. and {Ciroi}, S. and {Di Mille}, F. and {Schramm}, M. and {Tang}, S. and {Buckley}, D.~A.~H. and {Gromadzki}, M. and {Jin}, C. and {Buchner}, J.},
        title = "{Deciphering the extreme X-ray variability of the nuclear transient eRASSt J045650.3{\ensuremath{-}}203750. A likely repeating partial tidal disruption event}",
      journal = {\aap},
         year = 2023,
        month = jan,
       volume = {669},
          eid = {A75},
        pages = {A75},
          doi = {10.1051/0004-6361/202244805},
archivePrefix = {arXiv},
       eprint = {2208.12452},
 primaryClass = {astro-ph.HE},
       adsurl = {https://ui.adsabs.harvard.edu/abs/2023A&A...669A..75L}
}

@ARTICLE{Tucker2021,
       author = {{Tucker}, M.~A. and {Shappee}, B.~J. and {Hinkle}, J.~T. and {Neustadt}, J.~M.~M. and {Eracleous}, M. and {Kochanek}, C.~S. and {Prieto}, J.~L. and {Payne}, A.~V. and {Galbany}, L. and {Anderson}, J.~P. and {Auchettl}, K. and {Auge}, C. and {Holoien}, Thomas W. -S.},
        title = "{An AMUSING look at the host of the periodic nuclear transient ASASSN-14ko reveals a second AGN}",
      journal = {\mnras},
         year = 2021,
        month = oct,
       volume = {506},
       number = {4},
        pages = {6014-6028},
          doi = {10.1093/mnras/stab2085},
archivePrefix = {arXiv},
       eprint = {2011.05998},
 primaryClass = {astro-ph.GA},
       adsurl = {https://ui.adsabs.harvard.edu/abs/2021MNRAS.506.6014T}
}

@ARTICLE{Lightman74,
       author = {{Lightman}, Alan P. and {Eardley}, Douglas M.},
        title = "{Black Holes in Binary Systems: Instability of Disk Accretion}",
      journal = {\apjl},
         year = 1974,
        month = jan,
       volume = {187},
        pages = {L1},
          doi = {10.1086/181377},
       adsurl = {https://ui.adsabs.harvard.edu/abs/1974ApJ...187L...1L}
}

@ARTICLE{Payne_2021,
       author = {{Payne}, Anna V. and {Shappee}, Benjamin J. and {Hinkle}, Jason T. and {Vallely}, Patrick J. and {Kochanek}, Christopher S. and {Holoien}, Thomas W. -S. and {Auchettl}, Katie and {Stanek}, K.~Z. and {Thompson}, Todd A. and {Neustadt}, Jack M.~M. and {Tucker}, Michael A. and {Armstrong}, James D. and {Brimacombe}, Joseph and {Cacella}, Paulo and {Cornect}, Robert and {Denneau}, Larry and {Fausnaugh}, Michael M. and {Flewelling}, Heather and {Grupe}, Dirk and {Heinze}, A.~N. and {Lopez}, Laura A. and {Monard}, Berto and {Prieto}, Jose L. and {Schneider}, Adam C. and {Sheppard}, Scott S. and {Tonry}, John L. and {Weiland}, Henry},
        title = "{ASASSN-14ko is a Periodic Nuclear Transient in ESO 253-G003}",
      journal = {\apj},
         year = 2021,
        month = apr,
       volume = {910},
       number = {2},
          eid = {125},
        pages = {125},
          doi = {10.3847/1538-4357/abe38d},
archivePrefix = {arXiv},
       eprint = {2009.03321},
 primaryClass = {astro-ph.HE},
       adsurl = {https://ui.adsabs.harvard.edu/abs/2021ApJ...910..125P}
}

@ARTICLE{Stone2012,
       author = {{Stone}, Nicholas and {Loeb}, Abraham},
        title = "{Observing Lense-Thirring Precession in Tidal Disruption Flares}",
      journal = {\prl},
         year = 2012,
        month = feb,
       volume = {108},
       number = {6},
          eid = {061302},
        pages = {061302},
          doi = {10.1103/PhysRevLett.108.061302},
archivePrefix = {arXiv},
       eprint = {1109.6660},
 primaryClass = {astro-ph.HE},
       adsurl = {https://ui.adsabs.harvard.edu/abs/2012PhRvL.108f1302S}
}

@ARTICLE{Mummery2026_lt,
       author = {{Mummery}, Andrew and {Quataert}, Eliot},
        title = "{The chirping of Lense-Thirring precession in tidal disruption event accretion flows}",
      journal = {arXiv e-prints},
         year = 2026,
        month = sep,
          eid = {arXiv:2609.22559},
        pages = {arXiv:2609.22559},
archivePrefix = {arXiv},
       eprint = {2609.22559},
 primaryClass = {astro-ph.HE},
       adsurl = {https://ui.adsabs.harvard.edu/abs/2026arXiv260922559M}
}

@ARTICLE{Linial_Sari_2023,
       author = {{Linial}, Itai and {Sari}, Re'em},
        title = "{Unstable Mass Transfer from a Main-sequence Star to a Supermassive Black Hole and Quasiperiodic Eruptions}",
      journal = {\apj},
         year = 2023,
        month = mar,
       volume = {945},
       number = {2},
          eid = {86},
        pages = {86},
          doi = {10.3847/1538-4357/acbd3d},
archivePrefix = {arXiv},
       eprint = {2211.09851},
 primaryClass = {astro-ph.HE},
       adsurl = {https://ui.adsabs.harvard.edu/abs/2023ApJ...945...86L}
}

@ARTICLE{Miniutti_23a,
       author = {{Miniutti}, G. and {Giustini}, M. and {Arcodia}, R. and {Saxton}, R.~D. and {Read}, A.~M. and {Bianchi}, S. and {Alexander}, K.~D.},
        title = "{Repeating tidal disruptions in GSN 069: Long-term evolution and constraints on quasi-periodic eruptions' models}",
      journal = {\aap},
         year = 2023,
        month = feb,
       volume = {670},
          eid = {A93},
        pages = {A93},
          doi = {10.1051/0004-6361/202244512},
archivePrefix = {arXiv},
       eprint = {2207.07511},
 primaryClass = {astro-ph.HE},
       adsurl = {https://ui.adsabs.harvard.edu/abs/2023A&A...670A..93M}
}

@ARTICLE{Neilsen2011,
       author = {{Neilsen}, Joseph and {Remillard}, Ronald A. and {Lee}, Julia C.},
        title = "{The Physics of the ``Heartbeat'' State of GRS 1915+105}",
      journal = {\apj},
         year = 2011,
        month = aug,
       volume = {737},
       number = {2},
          eid = {69},
        pages = {69},
          doi = {10.1088/0004-637X/737/2/69},
archivePrefix = {arXiv},
       eprint = {1106.0298},
 primaryClass = {astro-ph.HE},
       adsurl = {https://ui.adsabs.harvard.edu/abs/2011ApJ...737...69N}
}

@ARTICLE{Belloni2000,
       author = {{Belloni}, T. and {Klein-Wolt}, M. and {M{\'e}ndez}, M. and {van der Klis}, M. and {van Paradijs}, J.},
        title = "{A model-independent analysis of the variability of GRS 1915+105}",
      journal = {\aap},
         year = 2000,
        month = mar,
       volume = {355},
        pages = {271-290},
          doi = {10.48550/arXiv.astro-ph/0001103},
archivePrefix = {arXiv},
       eprint = {astro-ph/0001103},
 primaryClass = {astro-ph},
       adsurl = {https://ui.adsabs.harvard.edu/abs/2000A&A...355..271B}
}

@ARTICLE{Linial_Metzger_23,
       author = {{Linial}, Itai and {Metzger}, Brian D.},
        title = "{EMRI + TDE = QPE: Periodic X-Ray Flares from Star-Disk Collisions in Galactic Nuclei}",
      journal = {\apj},
         year = 2023,
        month = nov,
       volume = {957},
       number = {1},
          eid = {34},
        pages = {34},
          doi = {10.3847/1538-4357/acf65b},
archivePrefix = {arXiv},
       eprint = {2303.16231},
 primaryClass = {astro-ph.HE},
       adsurl = {https://ui.adsabs.harvard.edu/abs/2023ApJ...957...34L}
}

@ARTICLE{Franchini_23,
       author = {{Franchini}, Alessia and {Bonetti}, Matteo and {Lupi}, Alessandro and {Miniutti}, Giovanni and {Bortolas}, Elisa and {Giustini}, Margherita and {Dotti}, Massimo and {Sesana}, Alberto and {Arcodia}, Riccardo and {Ryu}, Taeho},
        title = "{Quasi-periodic eruptions from impacts between the secondary and a rigidly precessing accretion disc in an extreme mass-ratio inspiral system}",
      journal = {\aap},
         year = 2023,
        month = jul,
       volume = {675},
          eid = {A100},
        pages = {A100},
          doi = {10.1051/0004-6361/202346565},
archivePrefix = {arXiv},
       eprint = {2304.00775},
 primaryClass = {astro-ph.HE},
       adsurl = {https://ui.adsabs.harvard.edu/abs/2023A&A...675A.100F}
}

@ARTICLE{Manukian2013,
       author = {{Manukian}, Haik and {Guillochon}, James and {Ramirez-Ruiz}, Enrico and {O'Leary}, Ryan M.},
        title = "{Turbovelocity Stars: Kicks Resulting from the Tidal Disruption of Solitary Stars}",
      journal = {\apjl},
         year = 2013,
        month = jul,
       volume = {771},
       number = {2},
          eid = {L28},
        pages = {L28},
          doi = {10.1088/2041-8205/771/2/L28},
archivePrefix = {arXiv},
       eprint = {1305.4634},
 primaryClass = {astro-ph.HE},
       adsurl = {https://ui.adsabs.harvard.edu/abs/2013ApJ...771L..28M}
}

@ARTICLE{Cufari2023,
       author = {{Cufari}, M. and {Nixon}, C.~J. and {Coughlin}, Eric R.},
        title = "{Tidal capture of stars by supermassive black holes: implications for periodic nuclear transients and quasi-periodic eruptions}",
      journal = {\mnras},
         year = 2023,
        month = mar,
       volume = {520},
       number = {1},
        pages = {L38-L41},
          doi = {10.1093/mnrasl/slad001},
archivePrefix = {arXiv},
       eprint = {2301.01300},
 primaryClass = {astro-ph.HE},
       adsurl = {https://ui.adsabs.harvard.edu/abs/2023MNRAS.520L..38C}
}

@article{Vurm_25,
  author = {{Vurm}, Indrek and {Linial}, Itai and {Metzger}, Brian D.},
  title = {{Radiation Transport Simulations of Quasiperiodic Eruptions from Star─Disk Collisions}},
  journal = {\apj},
  year = {2025},
  month = apr,
  volume = {983},
  number = {1},
  eid = {40},
  pages = {40},
  doi = {10.3847/1538-4357/adb74d},
  archiveprefix = {arXiv},
  eprint = {2410.05166},
  primaryclass = {astro-ph.HE},
  adsurl = {https://ui.adsabs.harvard.edu/abs/2025ApJ...983...40V},
}

@article{2024ApJ...970L..23W,
  author = {{Wevers}, T. and {French}, K.~D. and {Zabludoff}, A.~I. and {Fischer}, T.~C. and {Rowlands}, K. and {Guolo}, M. and {Dalla Barba}, B. and {Arcodia}, R. and {Berton}, M. and {Bian}, F. and {Linial}, I. and {Miniutti}, G. and {Pasham}, D.~R.},
  title = {{X-Ray Quasi-periodic Eruptions and Tidal Disruption Events Prefer Similar Host Galaxies}},
  journal = {\apjl},
  year = {2024},
  month = jul,
  volume = {970},
  number = {1},
  eid = {L23},
  pages = {L23},
  doi = {10.3847/2041-8213/ad5f1b},
  archiveprefix = {arXiv},
  eprint = {2406.02678},
  primaryclass = {astro-ph.HE},
  adsurl = {https://ui.adsabs.harvard.edu/abs/2024ApJ...970L..23W},
}
\bibliographystyle{aasjournal}

\end{document}